%% file: main.tex
\documentclass[letterpaper]{article} % DO NOT CHANGE THIS
\usepackage[preprint]{aaai2027}
\usepackage[hyphens]{url}  % DO NOT CHANGE THIS
\usepackage{graphicx} % DO NOT CHANGE THIS
\usepackage{natbib}  % DO NOT CHANGE THIS AND DO NOT ADD ANY OPTIONS TO IT
\usepackage{caption} % DO NOT CHANGE THIS AND DO NOT ADD ANY OPTIONS TO IT
\usepackage{algorithm}
\usepackage{algorithmic}

\usepackage{newfloat}
\usepackage{listings}
\usepackage{amsmath}
\usepackage{amssymb}

\DeclareCaptionStyle{ruled}{labelfont=normalfont,labelsep=colon,strut=off} % DO NOT CHANGE THIS
\floatstyle{ruled}
\newfloat{listing}{tb}{lst}{}
\floatname{listing}{Listing}

\usepackage{booktabs}
\usepackage{array}

\title{ACES: Adaptive Cooperative Coevolution via Search Decomposition for Multi-Agent Reinforcement Learning}
\author{
    Haoxu Wang\textsuperscript{\rm 1},
    Ming-Chu Yang\textsuperscript{\rm 1},
    Feng-Feng Wei\textsuperscript{\rm 1},
    Yingjie Wang\textsuperscript{\rm 2},
    Wei-Neng Chen\textsuperscript{\rm 1}\corresponding
}
\affiliations{
    \textsuperscript{\rm 1}South China University of Technology, Guangzhou, China\\
    \textsuperscript{\rm 2}Yantai University, Yantai, China\\
    cschenwn@scut.edu.cn
}

\begin{document}

\maketitle

\begin{abstract}
\input{sections/00_abstract}
\end{abstract}

\begin{links}
    \link{Code}{https://github.com/Heoi-Wang/ACES}
\end{links}

\input{sections/01_introduction}
\input{sections/02_preliminaries}
\input{sections/02_related_work}
\input{sections/03_method}

\input{sections/04_experiments}
\input{sections/05_conclusion}

\section*{Acknowledgments}
This work was supported in part by the National Natural Science Foundation
of China under Grants~U23B2058 and 62406113, and in part by the Guangdong
Basic and Applied Basic Research Foundation under Grant~2025A1515012028.

\bibliography{references}

\input{appendix/appendix}

\end{document}

%% file: sections/00_abstract.tex
Integrating multi-agent reinforcement learning (MARL) with evolutionary algorithms (EAs) offers a promising approach to cooperative policy optimization. However, existing methods maintain a fixed full-team search scope throughout training, failing to leverage the value estimates from MARL to organize evolutionary search and overlooking nonuniform coupling among agent policies. 
This fixed setup entangles weakly coupled policies in redundant joint optimization, exacerbating evolutionary search inefficiency in the high-dimensional joint policy space. Meanwhile, coupling-unaware evolutionary updates under such a paradigm can disrupt established coordination among strongly coupled policies, hindering EAs from generating high-quality policies for MARL training.
To address these issues, we propose Adaptive Cooperative Coevolution via Search Decomposition (ACES).
By estimating dynamic search coupling among agent policies from the centralized critic, ACES adaptively decomposes full-team evolutionary search into coupling-aligned group-level subproblems, enabling more effective search in the high-dimensional joint policy space.
Building on this decomposition, ACES casts each resulting group as the unit of cooperative coevolution, jointly evolving strongly coupled policies as coordinated units to support the preservation and refinement of their coordination and generate higher-quality policies for MARL training.
Experiments on challenging continuous and discrete tasks demonstrate that ACES consistently improves multiple MARL backbones and outperforms state-of-the-art MARL and hybrid MARL-EA baselines. 

%% file: sections/01_introduction.tex
\section{Introduction}

Multi-agent reinforcement learning (MARL) has shown growing promise across various domains, including multi-robot cooperative control, autonomous driving~\cite{yu2024online}, and traffic signal control~\cite{zhang2024matlight}.
To facilitate cooperative policy learning, the widely adopted centralized training with decentralized execution (CTDE) paradigm~\citep{ackermann2019reducing,peng2021facmac,yu2022surprising,rashid2020monotonic} leverages global information during training while retaining decentralized decision-making for execution.
Within CTDE, this global information is often distilled into centralized value estimates, which have been further leveraged for credit assignment \citep{foerstercounterfactual2018}, coordinated policy optimization\citep{peng2021facmac}, and coordination-graph construction\citep{wangcontext}.
However, CTDE methods still rely primarily on gradient-based optimization, limiting exploration of the high-dimensional joint policy space and hindering the discovery of better coordination~\citep{christianos2020shared,li2022pmic,li2023race}.

To complement gradient-based learning, evolutionary algorithms (EAs) offer gradient-free, black-box policy optimization, using population-based search to maintain diverse candidate policies and enable broad exploration~\citep{back1993overview,such2017deep}.
Building on these merits, numerous evolutionary reinforcement learning algorithms (ERLs) have been developed to combine EAs with RL~\citep{khadka2018evolution,pourchot2019cem,DBLP:conf/iclr/HaoLTZFM23,li2024evorainbow,zhu2024two,10637292}, with evolutionary populations supplying diverse experience for RL training and gradient-updated policies feeding back into the population to guide evolution.
MERL~\citep{majumdar2020evolutionary} further extends this paradigm to cooperative MARL by evolving a population of multi-agent teams with a genetic algorithm under team-level rewards, while gradient-based MARL optimizes per-agent policies using agent-specific rewards.
RACE~\citep{li2023race} maintains a MARL team and a population of EA teams, using representation asymmetry and collaborative evolution to facilitate knowledge sharing and policy exploration.
Collectively, these advances position MARL-EA integration as a compelling paradigm that combines population-based exploration with gradient-based policy learning.

Despite these advances, existing works primarily facilitate MARL–EA collaboration through experience sharing, policy injection, and representation-level interaction.
Yet the organization of evolutionary search remains overlooked: existing methods retain a fixed full-team search scope throughout training~\citep{majumdar2020evolutionary,li2023race}, leaving a structural mismatch with the nonuniform, evolving dependencies among agent policies~\citep{sun2020scaling}. 
Specifically, how a policy change affects team return may depend strongly on some teammates' policies but weakly on others, and these dependencies may shift with policies and state distributions during training.
This mismatch brings about two notable drawbacks. First, fixed full-team search entangles weakly coupled policies in redundant joint optimization, compounding search inefficiency in the high-dimensional joint policy space as team size grows~\citep{yang2008large}.
Second, full-team evolutionary variation ignores policy coupling and cannot selectively evolve strongly coupled policy subsets as coordinated units~\citep{omidvar2013cooperative}. This impedes preserving and refining their coordination and hinders EAs from generating high-quality policies for MARL training.
Crucially, MARL value estimates capture the joint effects of agents' decisions on team return~\citep{foerstercounterfactual2018} and can therefore provide signals for characterizing inter-policy dependencies~\citep{wangcontext}.
Yet existing MARL–EA methods leave such signals untapped for structuring evolutionary search.

To address this structural mismatch, we propose \textbf{A}daptive \textbf{C}ooperative Co\textbf{E}volution via \textbf{S}earch Decomposition (\textbf{ACES}), which formulates the organization of multi-agent evolutionary search as an adaptive decomposition problem guided by MARL value estimates.
Specifically, ACES periodically estimates pairwise search coupling from the centralized critic by measuring nonadditive value effects of policy-induced paired action changes.
Using these coupling estimates, ACES adaptively decomposes full-team search into group-level subproblems, placing strongly coupled policies in the same subproblem while separating weakly coupled ones to avoid redundant joint optimization.
To incorporate this decomposition into evolutionary search, ACES performs cooperative coevolution over the resulting policy groups, selectively evolving strongly coupled policies as coordinated units to support the preservation and refinement of their coordination. The same groups also govern MARL-to-EA policy injection.

\noindent\textbf{Our main contributions are:}
\begin{itemize}
    \item We identify a structural mismatch between fixed full-team search and nonuniform, evolving policy dependencies, and formulate the organization of multi-agent evolutionary search as an adaptive decomposition problem.
    \item We propose ACES, a novel framework that uses pairwise search coupling derived from the centralized critic to adaptively decompose full-team evolutionary search into group-level subproblems and treats each resulting group as a unit of cooperative coevolution. This extends MARL–EA collaboration to the previously underexplored dimension of organizing evolutionary search.
    \item We evaluate ACES on MAMuJoCo~\citep{peng2021facmac} and SMAC~\citep{samvelyan2019starcraft}, where it consistently improves distinct MARL backbones, outperforms strong MARL and hybrid MARL–EA baselines, and produces higher-performing complete-team policies through evolutionary search. A controlled LBF analysis~\citep{christianos2020shared} further shows that critic-derived search coupling aligns with an interpretable coordination structure.
\end{itemize}

%% file: sections/02_preliminaries.tex
\section{Preliminaries}

\paragraph{Cooperative MARL.}
We consider a fully cooperative multi-agent task modeled as a decentralized
partially observable Markov decision process (Dec-POMDP)
$\mathcal{M}=\langle\mathcal{N},\mathcal{S},\{\mathcal{O}_i\}_{i=1}^{N},
\{\mathcal{A}_i\}_{i=1}^{N},P,\Omega,R,\rho_0,\gamma\rangle$
\citep{oliehoek2016concise}.
Here, $\mathcal{N}=\{1,\ldots,N\}$ is the agent set, $\mathcal{S}$ is the
state space, and $\mathcal{O}_i$ and $\mathcal{A}_i$ are the observation
and action spaces of agent $i$. The initial state is drawn from $\rho_0$.
At step $t$, the observation kernel $\Omega$ generates the joint observation
$\boldsymbol{o}_t=(o_{1,t},\ldots,o_{N,t})$. Each agent observes $o_{i,t}$
and selects $a_{i,t}$ according to its policy $\pi_i$, yielding the joint
action $\boldsymbol{a}_t=(a_{1,t},\ldots,a_{N,t})$.
The environment transitions according to $P(s_{t+1}\mid s_t,\boldsymbol{a}_t)$
and gives the shared reward $r_t=R(s_t,\boldsymbol{a}_t)$.
With discount factor $\gamma$, cooperative MARL seeks a joint policy
$\boldsymbol{\pi}=(\pi_1,\ldots,\pi_N)$ that maximizes
\begin{equation}
\label{eq:marl_objective}
J(\boldsymbol{\pi})
=\mathbb{E}_{\boldsymbol{\pi},\mathcal{M}}
\left[\sum_{t=0}^{\infty}\gamma^t r_t\right],
\end{equation}
where the expectation is over trajectories generated by $\boldsymbol{\pi}$
in $\mathcal{M}$.
Under centralized training with decentralized execution (CTDE), global information such as the state and joint actions may be used during training, while each agent executes its policy using only local information~\citep{rashid2020monotonic,peng2021facmac,yu2022surprising}.

\paragraph{Evolutionary Algorithms.}
Evolutionary algorithms (EAs) are population-based, gradient-free optimization methods that iteratively improve candidate solutions according to their fitness~\citep{back1993overview}. When applied to policy search, EAs encode candidate policies as evolutionary individuals~\citep{such2017deep}. In our multi-agent setting, let $\mathcal{E}=\{\boldsymbol{\pi}^{m}\}_{m=1}^{M}$ denote a population of $M$ full-team policies, where $\boldsymbol{\pi}^{m}=(\pi_1^{m},\ldots,\pi_N^{m})$ is the $m$-th evolutionary individual. For any complete team policy $\boldsymbol{\pi}$, we denote its empirical discounted return from one rollout episode by $\widehat{J}(\boldsymbol{\pi})$. ACES uses this quantity to define both full-team fitness and context-conditioned group fitness. Its evolutionary component employs a genetic algorithm (GA) with selection, crossover, and mutation~\citep{mitchell1998introduction}.

%% file: sections/02_related_work.tex
\section{Related Work}

\paragraph{Cooperative MARL and Structured Coordination.}
Research on cooperative MARL has advanced both learning under CTDE and the explicit modeling of inter-agent structure. Representative CTDE algorithms include counterfactual and centralized actor--critic methods such as COMA and MATD3~\citep{foerstercounterfactual2018,ackermann2019reducing}; value-factorization methods such as QMIX and QPLEX~\citep{rashid2020monotonic,wangqplex}; the factored centralized policy-gradient method FACMAC~\citep{peng2021facmac}; and policy-optimization methods such as MAPPO~\citep{yu2022surprising}. The HARL framework further develops sequential policy optimization for heterogeneous agents~\citep{zhong2024heterogeneous}, with recent work incorporating maximum-entropy objectives into heterogeneous-agent learning~\citep{liu2024maximum}.
A complementary line makes coordination structure explicit. DCG decomposes the joint action-value into individual utilities and pairwise payoff functions over a coordination graph~\citep{bohmer2020deep}, while CASEC and SOP-CG learn sparse or tractable graph structures for coordinated action selection~\citep{wangcontext,pmlr-v162-yang22a}. Role-learning methods instead promote specialization through learned role representations or role-conditioned policies~\citep{pmlr-v119-wang20f,wangrode,hu2024attention,goel2025r3dm}. At a coarser granularity, VAST factorizes values over variable agent sub-teams~\citep{phan2021vast}, GoMARL jointly learns dynamic group assignments and group-wise value functions~\citep{zang2023automatic}, and GACG augments coordination graphs with group-level dependencies~\citep{duan2024group}. These structures primarily support value representation, coordinated action selection, or MARL policy learning. In contrast, ACES uses current inter-policy dependencies to organize evolutionary search into coevolutionary subproblems.

\paragraph{Multi-Agent ERL.}
Evolutionary reinforcement learning (ERL) combines population-based evolutionary search with gradient-based RL, typically sharing rollout experience with an off-policy learner and periodically injecting its policy into the population~\citep{khadka2018evolution,10637292}. Subsequent methods integrate CEM with off-policy actor--critic updates, improve representation sharing, or combine complementary mechanisms for balancing evolutionary exploration and RL exploitation~\citep{pourchot2019cem,DBLP:conf/iclr/HaoLTZFM23,li2024evorainbow,zhu2024two}. Multi-agent ERL extends this interaction to cooperative teams. MERL combines team-level evolution under sparse global rewards with agent-level gradient learning from dense local rewards~\citep{majumdar2020evolutionary}, while NS-MERL introduces novelty-based individual fitness to encourage exploration~\citep{aydeniz2023novelty}. Evolution strategies have also been explored for multi-agent coordination, while broader EC--MAS research includes distributed black-box optimization through cooperating evolutionary agents~\citep{du2023evolution,chen2025confluence,chen2025multiagent}. Most closely related to our setting, RACE strengthens information exchange between a MARL team and a population of evolutionary teams through representation asymmetry and collaborative evolution~\citep{li2023race}. In team-population frameworks such as MERL and RACE, however, evolutionary search remains organized at the full-team level throughout training~\citep{majumdar2020evolutionary,li2023race}. ACES instead adaptively decomposes evolutionary updates over agent-policy groups according to critic-derived search coupling, while retaining a full-team population and complete-team evaluation.

\paragraph{Cooperative Coevolution for Policy Optimization.}
Cooperative coevolution (CC) addresses large-scale optimization by decomposing decision variables into subcomponents, optimizing them through separate subpopulations, and evaluating their combinations as complete solutions~\citep{yang2008large,omidvar2013cooperative}. Structure-aware CC has also used network communities to decompose large-scale combinatorial optimization problems into low-dimensional subproblems~\citep{zhao2020evolutionary}. CC has been applied to neural policy search at several internal granularities. CoSyNE coevolves individual synaptic weights~\citep{gomez2008accelerated}.
CCNCS decomposes high-dimensional policy parameters to scale negatively correlated search~\citep{yang2022evolutionary}. CoERL periodically regroups the parameters of a single policy and estimates partial update directions~\citep{hu2024evolutionary}, whereas CCQD coevolves fixed representation and decision components of a policy network~\citep{xue2024sample}. Prior methods therefore derive subproblems from explicit problem structure or decompose components within a single neural policy. In contrast, ACES keeps each actor network intact and adaptively groups agent-level policies within a joint team policy according to critic-derived search coupling.

%% file: sections/03_method.tex
\section{Method}

\begin{figure*}[t]
    \centering
    \includegraphics[width=0.95\textwidth]{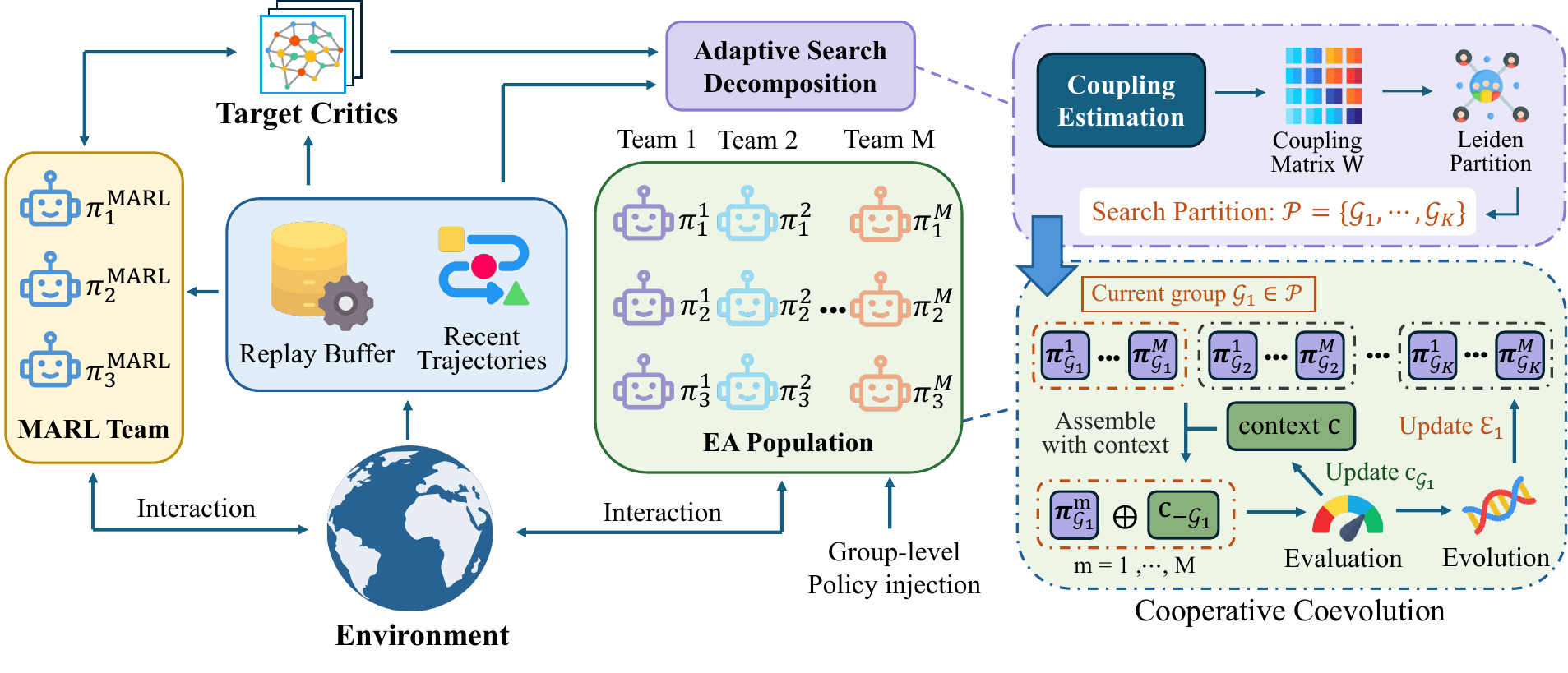}
    \caption{Overview of ACES. Target centralized critics estimate pairwise search coupling relative to the current context policy. The resulting partition organizes group-level cooperative coevolution; complete-team evaluation, experience sharing, and group-wise policy injection connect evolutionary search with MARL.}
    \label{fig:method-overview}
\end{figure*}

In this section, we present ACES, which builds on a hybrid MARL–EA framework that connects a MARL team with an EA population of full-team policies through experience sharing and policy injection. Its core design is to derive search coupling from MARL value estimates and use it to adapt the organization of evolutionary search. We first introduce critic-derived search coupling and explain how the resulting estimates guide the decomposition of full-team search into group-level subproblems. We next describe how the resulting policy groups serve as units of cooperative coevolution and finally present the complete training procedure. Figure~\ref{fig:method-overview} illustrates the overall framework.

\subsection{Critic-Derived Search Coupling}

ACES maintains a MARL team of decentralized actor policies, together with the target centralized critics used for MARL training, and an EA population $\mathcal{E}=\{\boldsymbol{\pi}^{m}\}_{m=1}^{M}$ of full-team actor policies. At each scheduled decomposition update, ACES estimates pairwise search coupling from the critics' value estimates relative to a context policy $\boldsymbol{c}=(c_1,\ldots,c_N)$, a full-team actor policy used as the reference; its update and role in group-level evaluation are described later. Specifically, the coupling score measures how far the critic-estimated joint effect of two policy-induced action changes deviates from the sum of their individual effects. Evolutionary fitness remains based on complete-team rollout returns.

Given a sampled state--joint-observation pair $(s,\boldsymbol{o})$ and a population individual $\boldsymbol{\pi}^{m}=(\pi_1^{m},\ldots,\pi_N^{m})$, let $\boldsymbol{a}^{c}$ and $\boldsymbol{a}^{m}$ denote the joint actions selected by $\boldsymbol{c}$ and $\boldsymbol{\pi}^{m}$, respectively, under the same evaluation-time action-selection rule. Starting from $\boldsymbol{a}^{c}$, we construct $\boldsymbol{a}^{i,m}$, $\boldsymbol{a}^{j,m}$, and $\boldsymbol{a}^{ij,m}$ by replacing the action of agent $i$, agent $j$, or both with their corresponding actions in $\boldsymbol{a}^{m}$. Both replacements come from the same population individual, so $\boldsymbol{a}^{ij,m}$ represents a paired change proposed by a single full-team candidate. Let $\{Q_{\ell}^{-}\}_{\ell=1}^{L}$ be the target centralized critics and $\overline{Q}^{-}=L^{-1}\sum_{\ell=1}^{L}Q_{\ell}^{-}$ their average. For agents $i<j$, we define
\begin{equation}
\label{eq:pairwise_interaction_response}
\begin{aligned}
\delta_{ij}^{m}(s,\boldsymbol{o})
={}&
\overline{Q}^{-}(s,\boldsymbol{a}^{ij,m})
-\overline{Q}^{-}(s,\boldsymbol{a}^{i,m})\\
&-\overline{Q}^{-}(s,\boldsymbol{a}^{j,m})
+\overline{Q}^{-}(s,\boldsymbol{a}^{c}).
\end{aligned}
\end{equation}
For a given sample and population individual, $\delta_{ij}^{m}=0$ indicates additive effects. A larger $\lvert\delta_{ij}^{m}\rvert$ means that the value effect of changing one policy depends more on whether the other changes simultaneously, making the pair less suitable for independent search. This pairwise difference can reflect higher-order interactions when it varies with the other agents' context actions.

ACES aggregates these interactions over $B$ state--joint-observation pairs sampled equally from recent MARL trajectories and trajectories generated by evolutionary elites. This exposes the estimator to states visited by both optimization processes. For each tuple $(b,i,j)$ with $i<j$, we uniformly draw a population index $m_{b,ij}\in\{1,\ldots,M\}$ and compute
\begin{equation}
\label{eq:aggregated_search_coupling}
\omega_{ij}
=\frac{1}{B}\sum_{b=1}^{B}
\left|
\delta_{ij}^{m_{b,ij}}(s_b,\boldsymbol{o}_b)
\right|.
\end{equation}
Taking the magnitude before averaging prevents interaction effects with opposite signs from canceling. Evaluating each unordered pair once and setting $\omega_{ji}=\omega_{ij}$ yields a symmetric nonnegative coupling matrix $\boldsymbol{W}=[\omega_{ij}]_{i,j=1}^{N}$, with $\omega_{ii}=0$.
Because $\boldsymbol{W}$ depends on the current target critics, context policy, EA population, and sampled states, each recomputation provides a stage-dependent estimate of search coupling. Computing $\boldsymbol{W}$ requires only stored samples and critic queries, with no additional environment rollouts.

\subsection{Adaptive Search Decomposition}

ACES formulates the organization of evolutionary search as an adaptive decomposition problem guided by the search coupling matrix $\boldsymbol{W}$. Let $\mathcal{P}=\{\mathcal{G}_1,\ldots,\mathcal{G}_K\}$ denote a partition of the agent set $\mathcal{N}$, where each group defines an evolutionary subproblem that jointly optimizes its member policies. Fixed full-team search corresponds to the special case $\mathcal{P}=\{\mathcal{N}\}$. Rather than fixing this partition throughout training, ACES adapts both the number and composition of policy groups according to the current coupling estimates.

The decomposition balances preserving necessary joint search against avoiding redundant joint optimization. Let $g_i\in\{1,\ldots,K\}$ denote the group containing agent $i$, and let $\bar{\omega}=\binom{N}{2}^{-1}\sum_{i<j}\omega_{ij}$ denote the mean pairwise coupling. ACES optimizes
\begin{equation}
\label{eq:cpm_partition}
\mathcal{P}^{\star}
\in
\underset{\mathcal{P}}{\arg\max}
\sum_{i<j}
\bigl(\omega_{ij}-\lambda\bar{\omega}\bigr)
\mathbb{I}[g_i=g_j],
\end{equation}
where $\mathbb{I}[\cdot]$ is the indicator function and $\lambda\geq0$ controls the decomposition granularity. For each pair assigned to the same group, the coupling term favors placing strongly coupled policies in the same subproblem, whereas the mean-scaled penalty discourages unnecessary co-assignment. Larger values of $\lambda$ produce finer decompositions, while scaling the penalty by $\bar{\omega}$ makes the objective invariant to a common rescaling of the coupling scores.

ACES approximately optimizes this weighted Constant Potts Model objective~\citep{traag2011narrow} using the Leiden algorithm~\citep{traag2019louvain}. When the mean coupling falls below a small numerical tolerance, ACES retains the current partition to avoid arbitrary regrouping under an uninformative coupling signal. At each scheduled decomposition update, ACES recomputes $\boldsymbol{W}$ and reoptimizes $\mathcal{P}$, allowing both group membership and the number of subproblems to adapt as search coupling changes. In this way, ACES reduces the number of policy components jointly varied in each subproblem, thereby lowering the effective search dimensionality while preserving joint search among strongly coupled policies.
\subsection{Group-Level Cooperative Coevolution}

The adaptive partition $\mathcal{P}$ decomposes full-team evolutionary search into group-level subproblems aligned with the current search coupling. ACES applies cooperative coevolution~\citep{yang2008large,omidvar2013cooperative} to optimize the resulting subproblems, treating each policy group $\mathcal{G}_k\in\mathcal{P}$ as an evolutionary search unit while evaluating its candidates under the complete-team objective. This allows strongly coupled policies to be selected and varied as a unit, helping preserve successful policy combinations and further refine their coordination.

For each group $\mathcal{G}_k\in\mathcal{P}$, let $\mathcal{E}_k=\{\boldsymbol{\pi}_{\mathcal{G}_k}^{m}\}_{m=1}^{M}$ denote the corresponding group-policy candidates extracted from the existing full-team population $\mathcal{E}$. When optimizing $\mathcal{G}_k$, ACES combines each candidate $\boldsymbol{\pi}_{\mathcal{G}_k}^{m}$ with the context complement $\boldsymbol{c}_{-\mathcal{G}_k}$, which is held fixed across all candidates for that group, to form a complete-team policy. The candidate fitness is defined as the mean return of the assembled policy over $R_{\mathrm{eval}}$ rollouts:
\begin{equation}
\label{eq:group_fitness}
F_k^{m}
=
\frac{1}{R_{\mathrm{eval}}}
\sum_{r=1}^{R_{\mathrm{eval}}}
\widehat{J}^{(r)}\!\left(
\boldsymbol{\pi}_{\mathcal{G}_k}^{m}
\oplus\boldsymbol{c}_{-\mathcal{G}_k}
\right),
\end{equation}
where $\oplus$ assembles the group candidate and its complement, and $\widehat{J}^{(r)}$ denotes the return of the $r$-th rollout. We select $m_k^{\star}\in\arg\max_{m\in\{1,\ldots,M\}} F_k^m$ and set $\boldsymbol{c}_{\mathcal{G}_k}\leftarrow\boldsymbol{\pi}_{\mathcal{G}_k}^{m_k^{\star}}$ before optimizing the next group.

At each evolutionary update, ACES treats one group $\mathcal{G}_k$ as the current subproblem and updates its candidate set $\mathcal{E}_k$ using selection, crossover, and mutation with elitist preservation, while keeping all policy components outside $\mathcal{G}_k$ unchanged during that update. When the partition changes, ACES updates only the grouping used for evolutionary search while retaining the existing full-team population. The same group structure also governs scheduled policy injection, with the corresponding MARL actor components $\boldsymbol{\pi}^{\mathrm{MARL}}_{\mathcal{G}_k}$ injected together into the EA population. The updated context policy supplies complements for subsequent group evaluations and serves as the reference for the next coupling-estimation update, thereby feeding coevolutionary progress into the next search decomposition.
\begin{algorithm}[!ht]
\caption{ACES}
\label{alg:overall}
\begin{algorithmic}[1]
\STATE \textbf{Initialize:} MARL actors $\boldsymbol{\pi}^{\mathrm{MARL}}$, centralized critics and target networks, EA population $\mathcal{E}$, and replay buffer $\mathcal{B}$
\STATE Set $\mathcal{P}\leftarrow\{\mathcal{N}\}$, $\boldsymbol{c}\leftarrow\boldsymbol{\pi}^{\mathrm{MARL}}$, and group queue $\mathcal{O}\leftarrow\operatorname{Shuffle}(\mathcal{P})$
\REPEAT
    \STATE \textbf{Update MARL:} collect MARL transitions into $\mathcal{B}$ and update the actors and critics from $\mathcal{B}$
    \IF{a decomposition update is scheduled after critic warm-up}
        \STATE \textbf{Estimate coupling:} compute $\boldsymbol{W}$ by Eqs.~\eqref{eq:pairwise_interaction_response}--\eqref{eq:aggregated_search_coupling} from the current target critics, context, population, and stored trajectories
        \STATE \textbf{Decompose search:} obtain $\mathcal{P}'$ by Eq.~\eqref{eq:cpm_partition}
        \STATE If $\mathcal{P}'\neq\mathcal{P}$, set $\mathcal{P}\leftarrow\mathcal{P}'$ and $\mathcal{O}\leftarrow\operatorname{Shuffle}(\mathcal{P})$
    \ENDIF
    \STATE \textbf{Select group:} reset $\mathcal{O}\leftarrow\operatorname{Shuffle}(\mathcal{P})$ if $\mathcal{O}=\varnothing$; set $\mathcal{G}_k\leftarrow\operatorname{Pop}(\mathcal{O})$
    \STATE \textbf{Evaluate group:} compute $F_k^m$ for $m=1,\ldots,M$ by
        Eq.~\eqref{eq:group_fitness} and store the rollout transitions in $\mathcal{B}$
    \STATE \textbf{Update context:} choose $m_k^{\star}\in\arg\max_m F_k^m$
        and set $\boldsymbol{c}_{\mathcal{G}_k}\leftarrow\boldsymbol{\pi}_{\mathcal{G}_k}^{m_k^{\star}}$
    \STATE \textbf{Evolve group:} apply selection, crossover, and mutation with elitist preservation to $\mathcal{E}_k$ within $\mathcal{E}$
    \STATE \textbf{Inject:} if scheduled, inject $\boldsymbol{\pi}^{\mathrm{MARL}}_{\mathcal{G}_k}$ into $\mathcal{E}_k$
\UNTIL{the environment-step budget is exhausted}
\STATE \textbf{return} $\boldsymbol{\pi}^{\mathrm{MARL}}$
\end{algorithmic}
\end{algorithm}
\paragraph{Overall Training.}
ACES integrates with off-policy CTDE actor-critic methods, using their centralized critics for search coupling estimation and a shared replay buffer for MARL--EA experience exchange. Training starts with $\mathcal{P}=\{\mathcal{N}\}$ and $\boldsymbol{c}=\boldsymbol{\pi}^{\mathrm{MARL}}$ during critic warm-up. Each iteration combines replay-based MARL learning with one group-level evolutionary update; after warm-up, scheduled decomposition and injection steps update the search organization and EA population. Experiences from both processes enter the shared replay buffer, and all environment interactions count toward the same budget. Algorithm~\ref{alg:overall} summarizes the procedure.

%% file: sections/04_experiments.tex
\section{Experiments}

\begin{figure*}[t]
    \centering
    \includegraphics[width=0.245\textwidth]{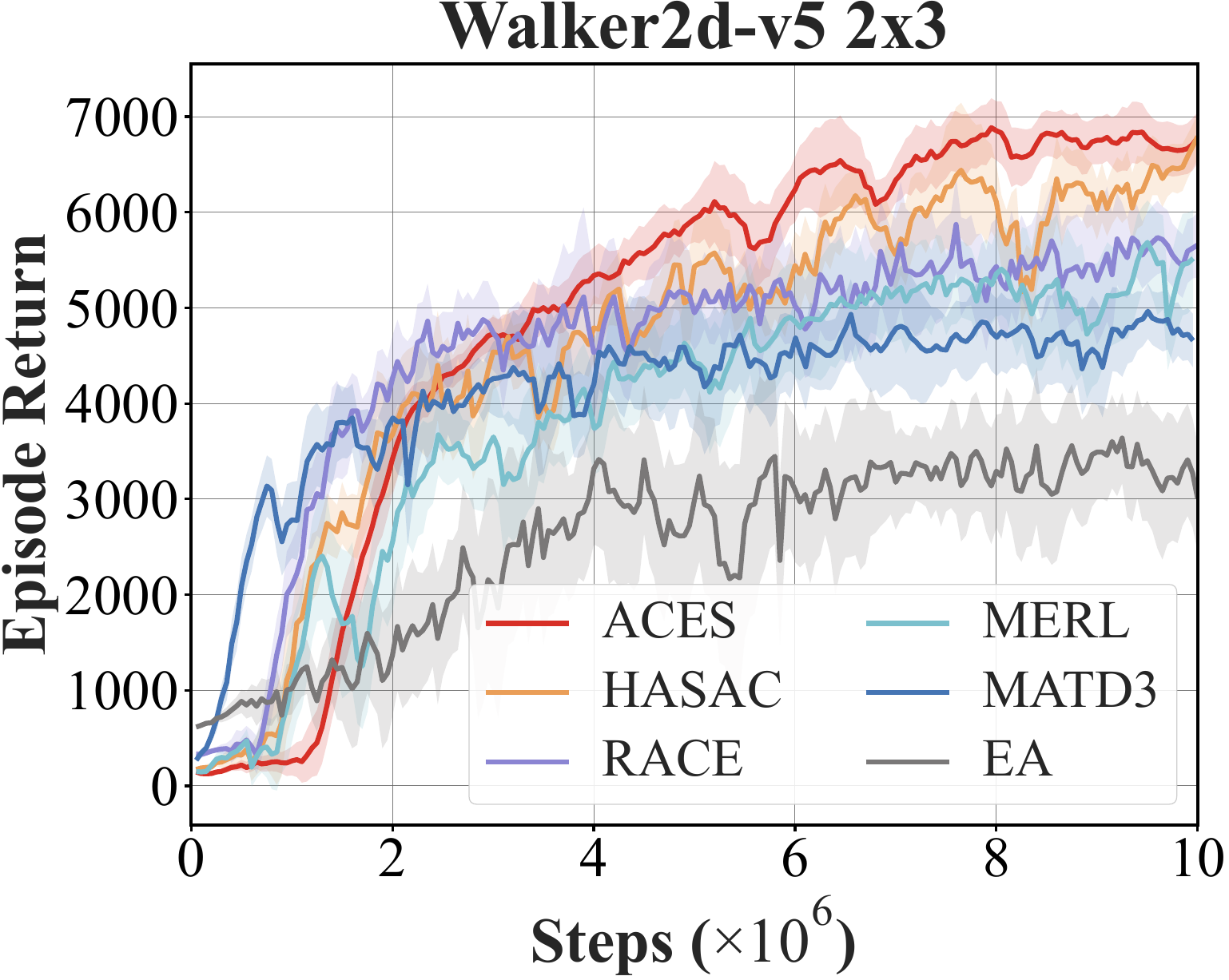}\hfill
    \includegraphics[width=0.245\textwidth]{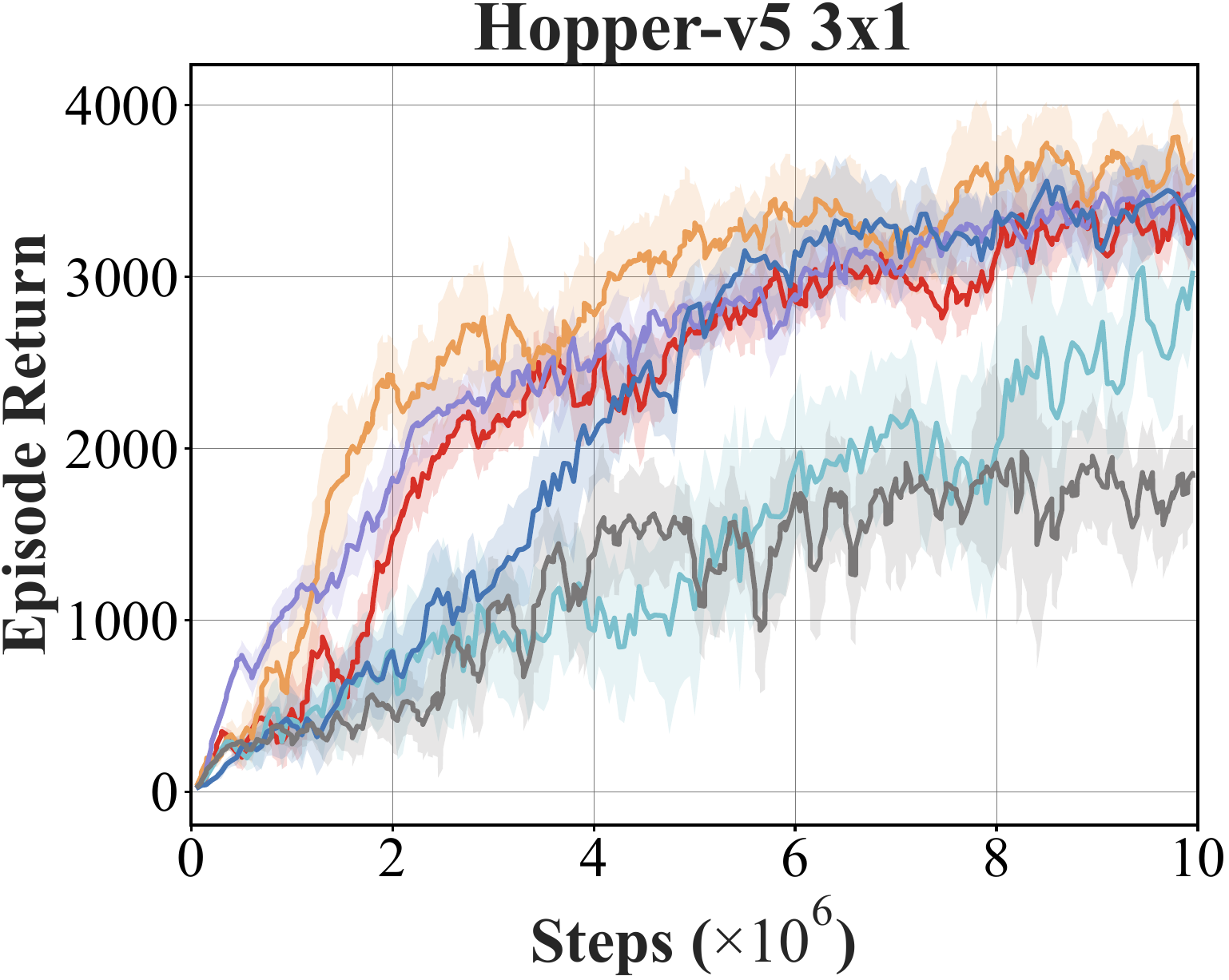}\hfill
    \includegraphics[width=0.245\textwidth]{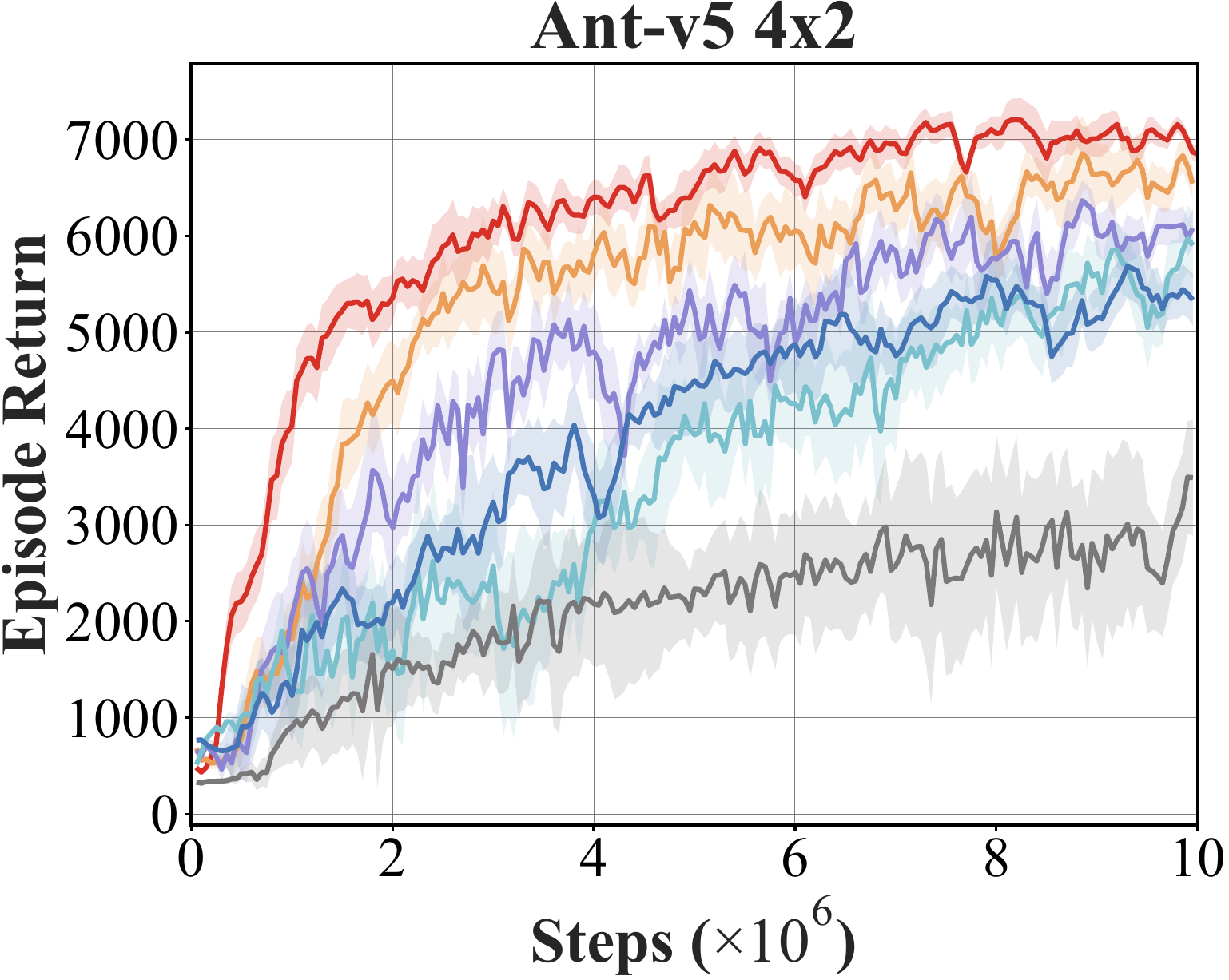}\hfill
    \includegraphics[width=0.245\textwidth]{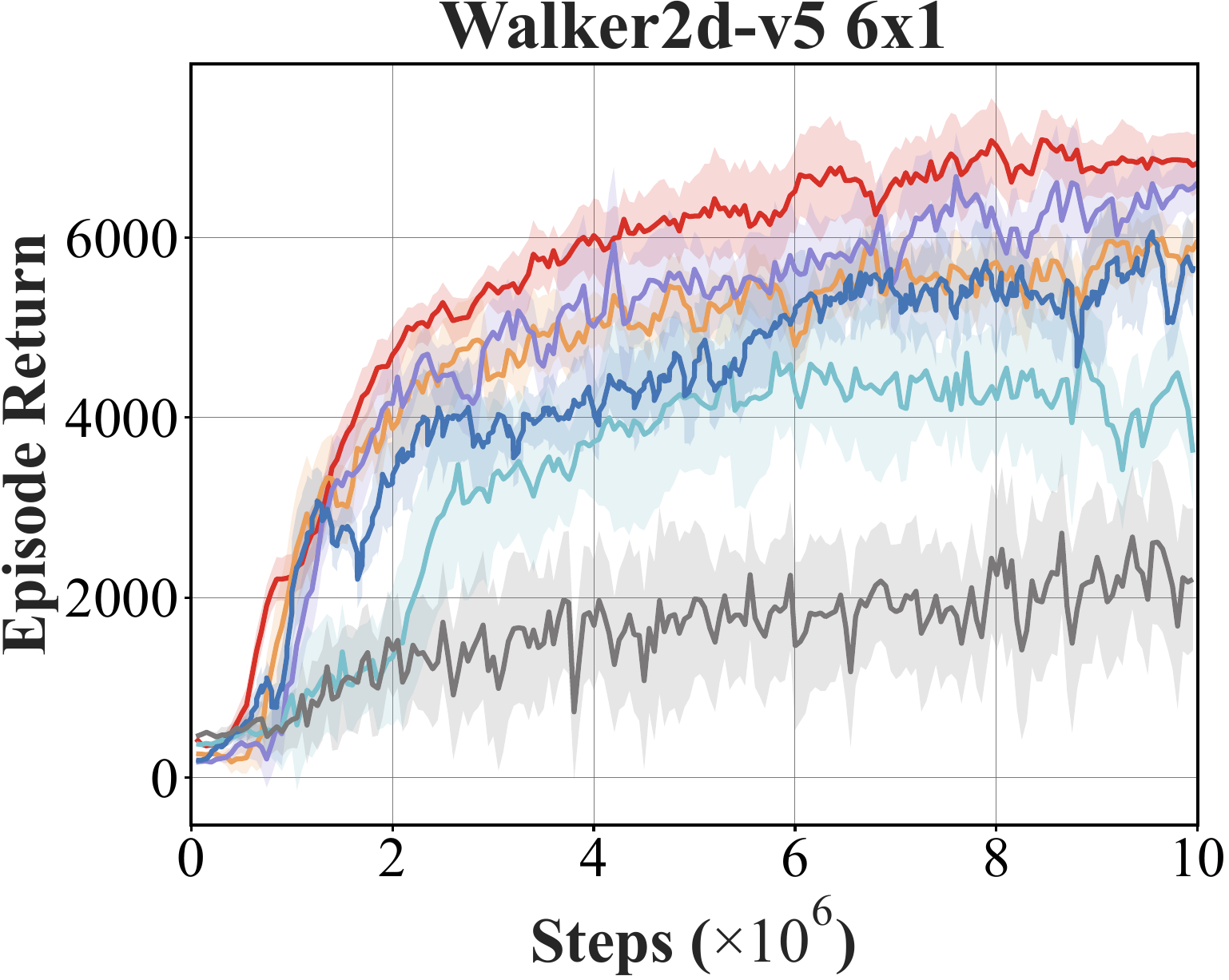}

    \includegraphics[width=0.245\textwidth]{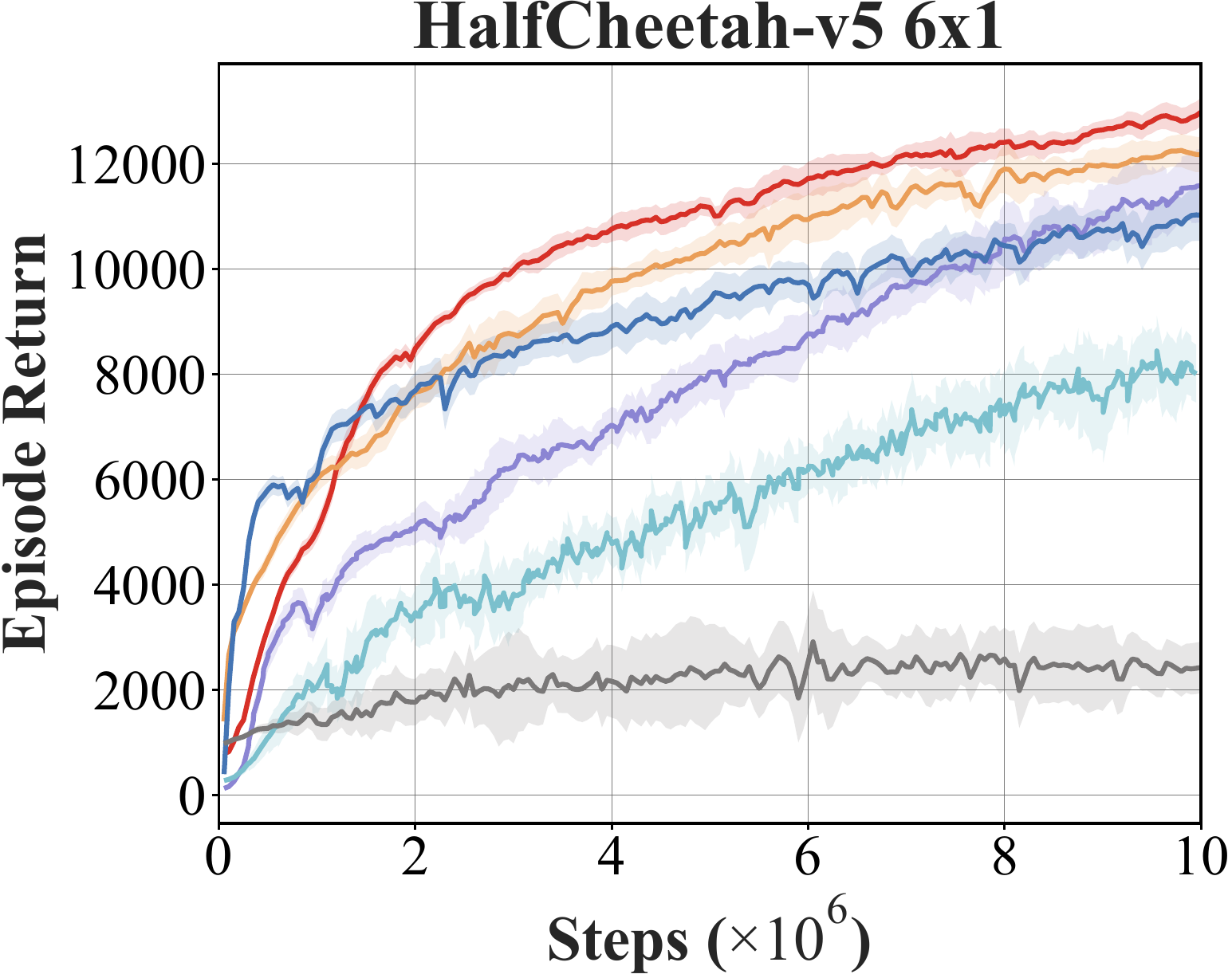}\hfill
    \includegraphics[width=0.245\textwidth]{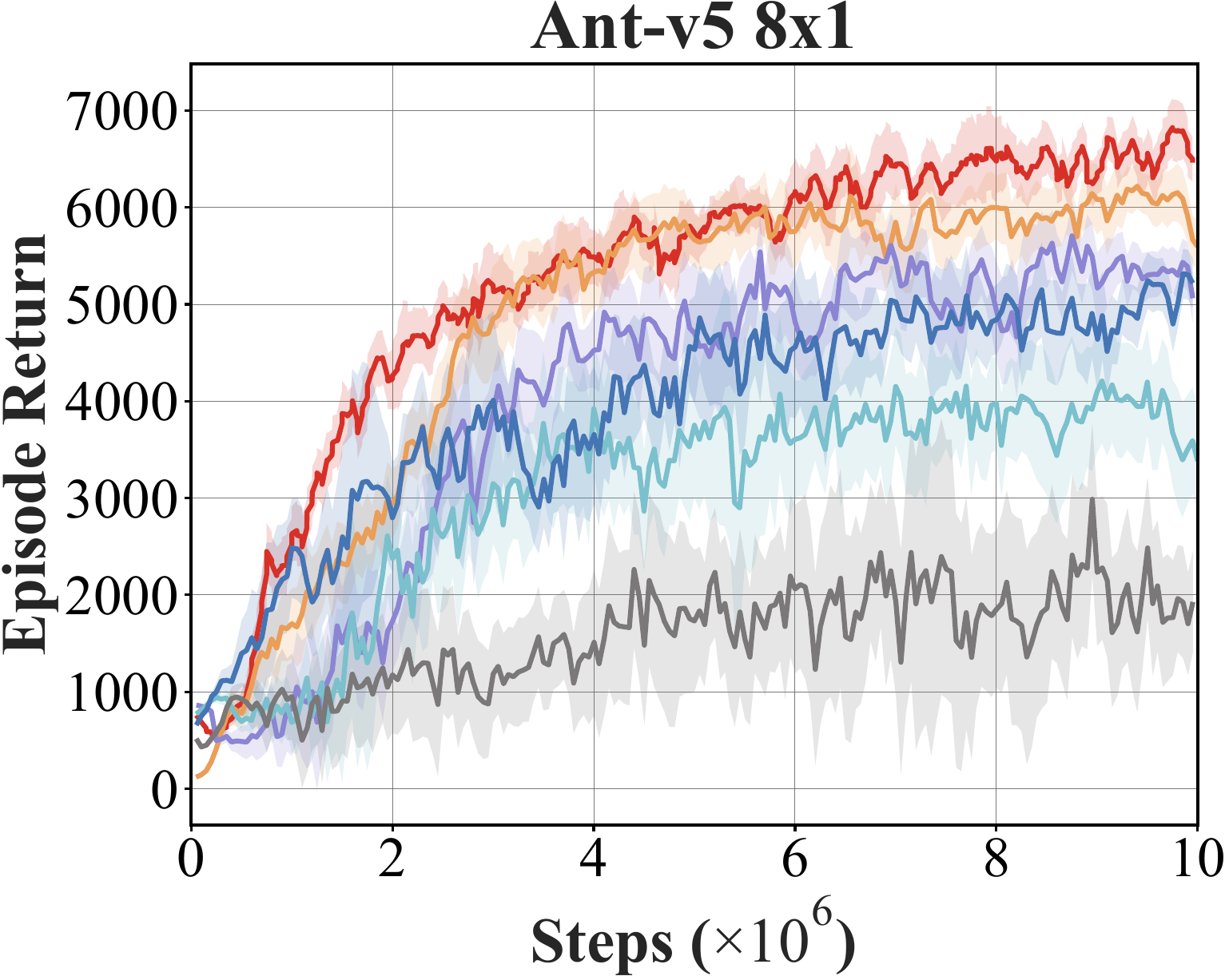}\hfill
    \includegraphics[width=0.245\textwidth]{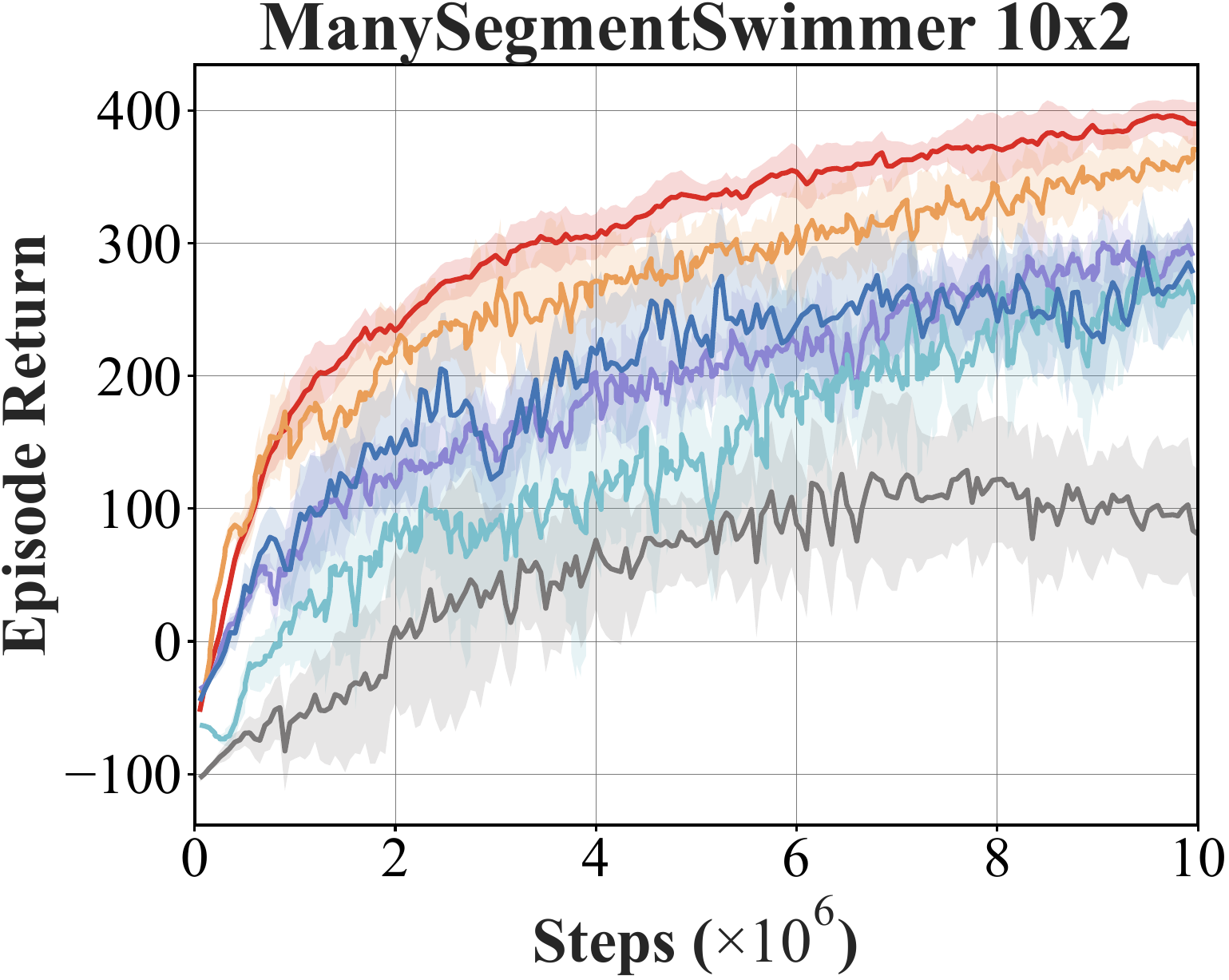}\hfill
    \includegraphics[width=0.245\textwidth]{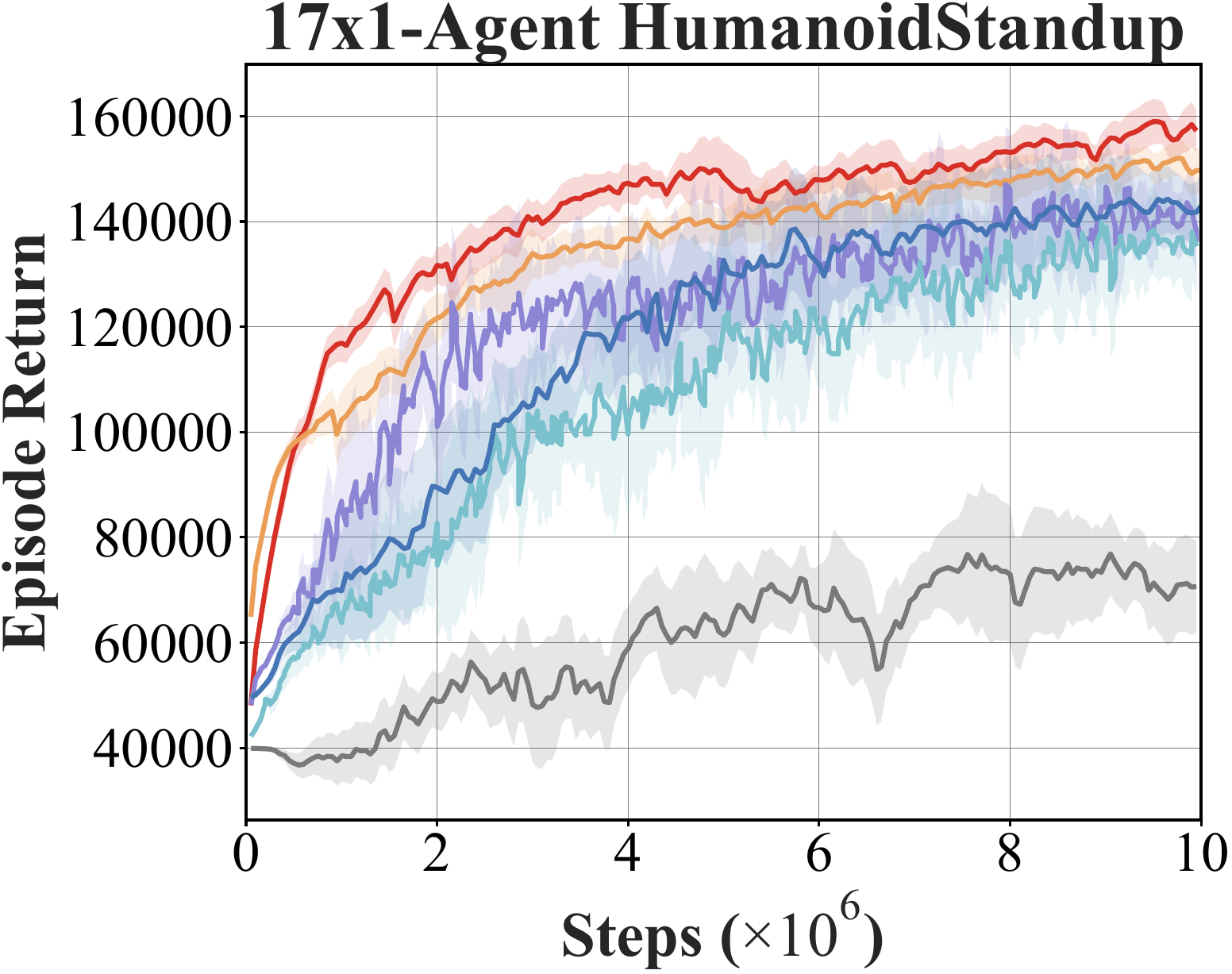}
    \caption{Evaluation episode returns on eight MAMuJoCo tasks, ordered by the number of agents. Solid lines show the mean over five seeds, and shaded regions denote 95\% confidence intervals. ACES uses MATD3 as its MARL backbone.}
    \label{fig:mamujoco}
\end{figure*}

\begin{table*}[t]
    \centering
    \small
    \setlength{\tabcolsep}{4.2pt}
    \begin{tabular}{@{}lcccccc@{}}
        \toprule
        & \multicolumn{3}{c}{MARL} & \multicolumn{2}{c}{MARL--EA} & \multicolumn{1}{c}{Ours} \\
        \cmidrule(lr){2-4}\cmidrule(lr){5-6}\cmidrule(l){7-7}
        Map (difficulty) & QMIX & FACMAC & HASAC & MERL & RACE & \textbf{ACES} \\
        \midrule
        2s3z (Easy)
        & $\underline{98.7\pm1.2}$ & $97.8\pm1.7$ & $\mathbf{99.3\pm0.6}$
        & $94.6\pm3.1$ & $98.2\pm1.4$ & $98.4\pm1.3$ \\
        3s5z (Hard)
        & $95.1\pm2.5$ & $92.4\pm4.8$ & $\underline{98.2\pm1.9}$
        & $91.7\pm5.6$ & $96.5\pm3.1$ & $\mathbf{98.9\pm0.5}$ \\
        10M\_vs\_11M (Hard)
        & $92.1\pm4.0$ & $88.6\pm6.7$ & $\underline{92.7\pm3.9}$
        & $78.9\pm9.3$ & $91.8\pm5.3$ & $\mathbf{94.7\pm4.8}$ \\
        MMM2 (Super Hard)
        & $88.8\pm7.7$ & $84.9\pm9.2$ & $\underline{93.4\pm3.2}$
        & $67.4\pm15.1$ & ${92.3\pm4.9}$ & $\mathbf{94.1\pm5.3}$ \\
        corridor (Super Hard)
        & $85.3\pm8.4$ & $73.6\pm13.8$ & $82.4\pm9.1$
        & $52.8\pm19.4$ & $\underline{87.1\pm5.6}$ & $\mathbf{87.5\pm8.9}$ \\
        6h\_vs\_8z (Super Hard)
        & $82.1\pm10.2$ & $76.3\pm11.1$ & $86.2\pm6.4$
        & $54.1\pm17.2$ & $\mathbf{88.7\pm7.6}$ & $\underline{87.1\pm5.1}$ \\
        \bottomrule
    \end{tabular}
    \caption{Final evaluation win rates (\%, higher is better) on SMAC. Values are means with 95\% confidence intervals over five seeds. Best and second-best means in each row are bolded and underlined, respectively.}
    \label{tab:smac}
\end{table*}

We conduct experiments to answer three questions: \textbf{(RQ1)} Can ACES improve different MARL backbones and outperform MARL and hybrid MARL-EA baselines? \textbf{(RQ2)} Can adaptive search decomposition improve MARL performance and the quality of evolved policies, and how do its key design choices affect these outcomes? \textbf{(RQ3)} Do critic-derived coupling estimates capture interpretable policy dependencies and induce search decompositions that evolve during training?

\subsection{Experimental Setup}

We evaluate ACES on MAMuJoCo~\citep{peng2021facmac} for continuous control across diverse morphologies and team sizes and on SMAC~\citep{samvelyan2019starcraft} for discrete multi-agent control, using MATD3~\citep{ackermann2019reducing} and FACMAC~\citep{peng2021facmac} as the respective MARL backbones. We compare against the corresponding MARL backbone, HASAC~\citep{liu2024maximum}, MERL~\citep{majumdar2020evolutionary}, and RACE~\citep{li2023race} on both benchmarks, and additionally include EA~\citep{khadka2018evolution} on MAMuJoCo and QMIX~\citep{rashid2020monotonic} on SMAC. Performance is measured by episode return on MAMuJoCo and win rate on SMAC. To complement these benchmark evaluations, we construct a controlled LBF instance~\citep{christianos2020shared} with an interpretable coordination pattern to examine whether critic-derived coupling aligns with the task structure.

All methods are trained under the same total environment-interaction budget for each task. For comparisons with full-team evolutionary baselines, we set $R_{\mathrm{eval}}$ to match their per-candidate rollout count. ACES uses a population size of $M=5$ across all tasks, and we report means with 95\% confidence intervals over five independent runs. Appendices~\ref{app:implementation}--\ref{app:complexity} provide implementation details, hyperparameters, and additional analyses.

\subsection{Overall Performance}

To answer RQ1, Figure~\ref{fig:mamujoco} and Table~\ref{tab:smac} compare ACES with the baselines described above on MAMuJoCo and SMAC, respectively.

On MAMuJoCo, ACES improves upon its MATD3 backbone and MERL on all eight tasks, exceeds RACE on seven, and achieves the highest final mean return on seven, while remaining competitive with the best-performing methods on Hopper-v5 $3\times1$.

On SMAC, ACES improves upon its FACMAC backbone and MERL on all six maps, exceeds RACE on five, achieves the highest mean win rate on four, and ranks among the top three on all six. Together, these results show that ACES consistently strengthens distinct MARL backbones and achieves broad gains over hybrid MARL-EA baselines across continuous- and discrete-action cooperative tasks.

\begin{figure}[t]
    \centering
    \includegraphics[width=0.49\columnwidth]{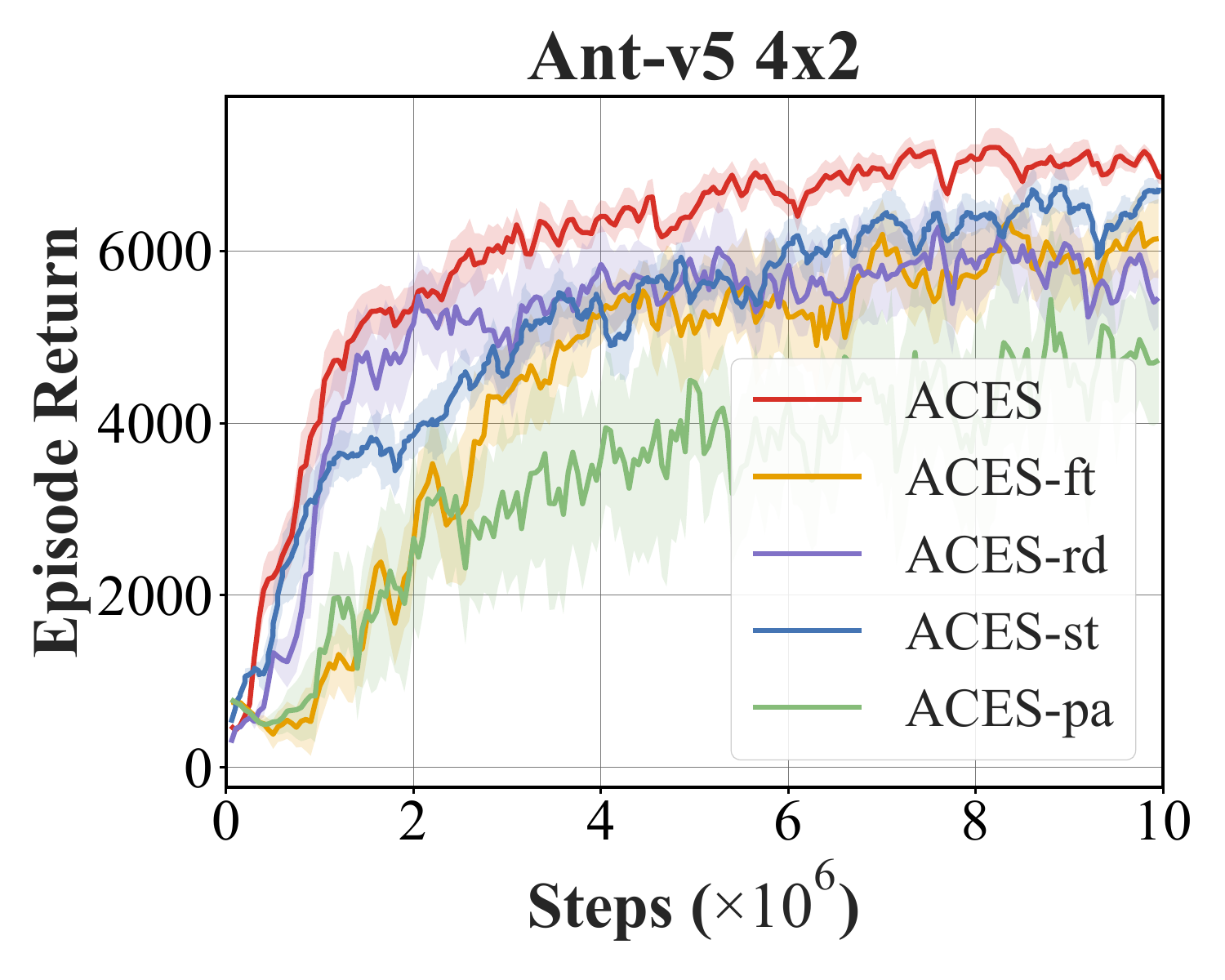}\hfill
    \includegraphics[width=0.49\columnwidth]{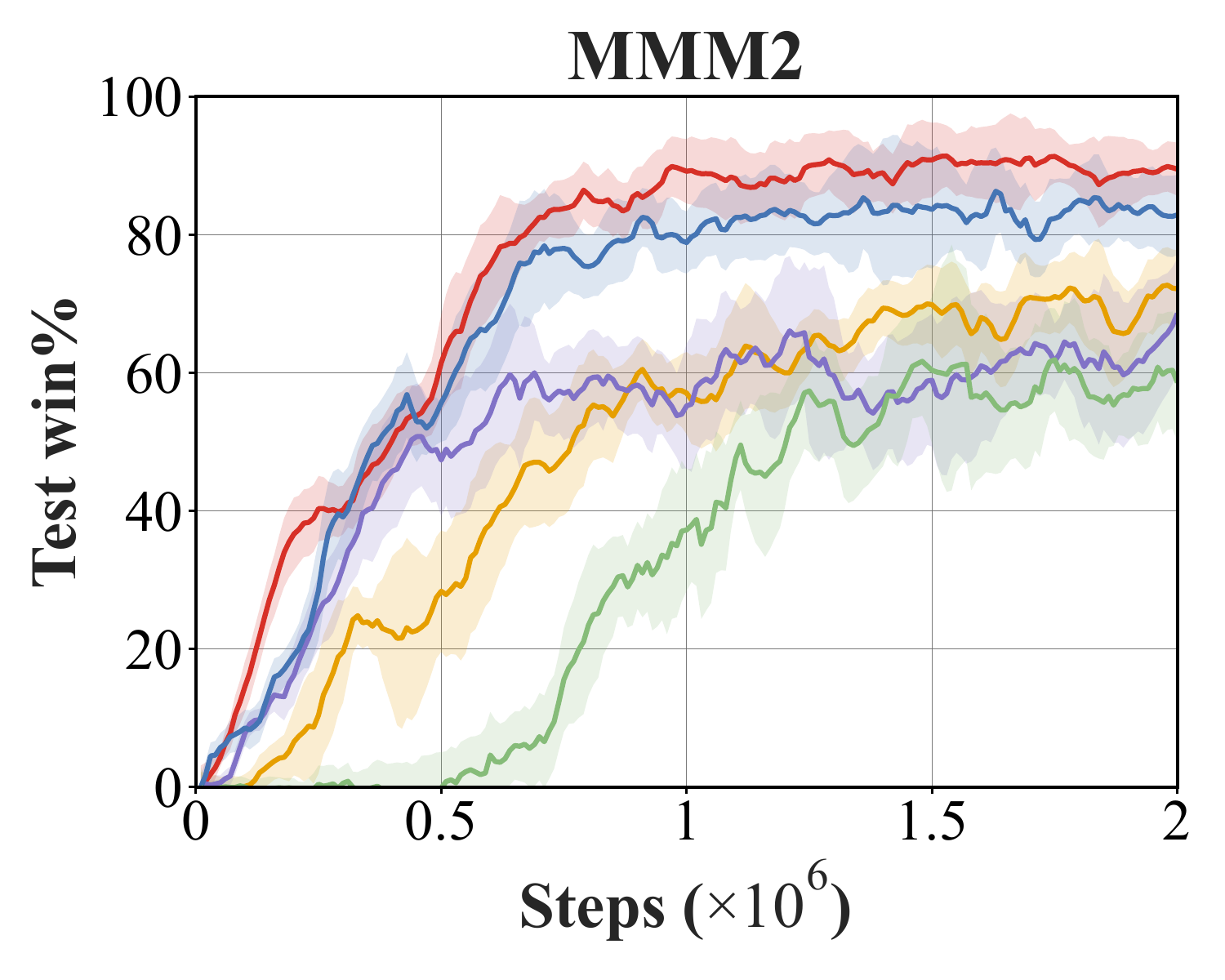}
    \caption{Evaluation performance under alternative search organizations on Ant-v5 $4\times2$ (episode return) and MMM2 (test win rate). Curves show five-seed means, and shaded regions denote 95\% confidence intervals.}
    \label{fig:partition-variants}
\end{figure}

\begin{figure}[t]
    \centering
    \includegraphics[width=\columnwidth]{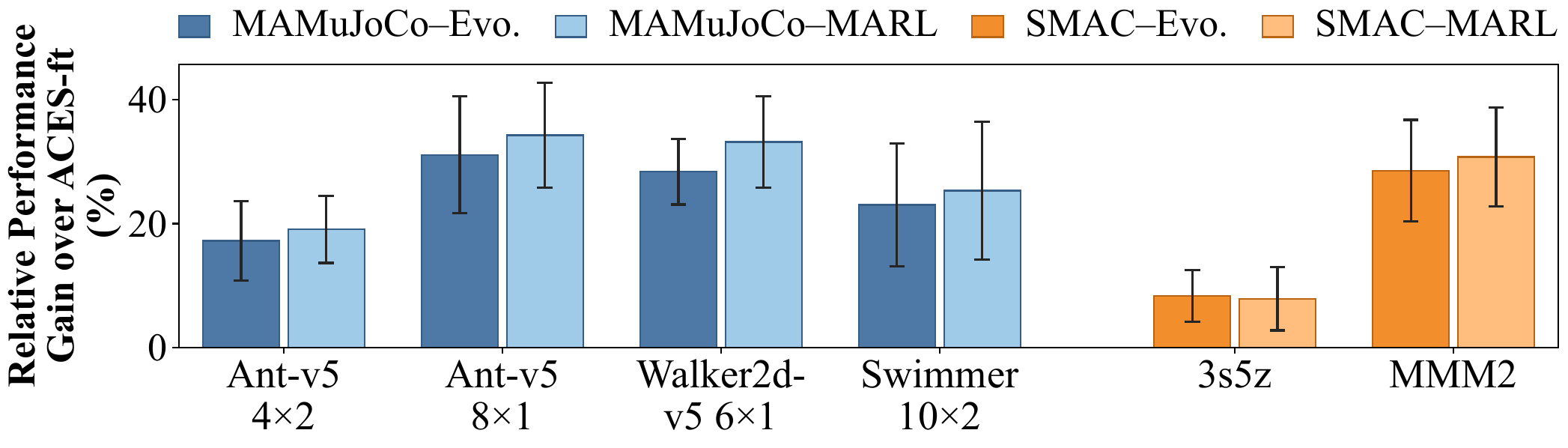}
    \caption{Final-window performance gains of ACES over ACES-ft across six tasks. Evo. compares the ACES context policy with the ACES-ft population elite, whereas MARL compares the MARL team policies learned by the two methods. Gains are computed per seed over matched checkpoints in the final 10\% of training; error bars denote 95\% confidence intervals over five seeds.}
    \label{fig:partition-gains}
\end{figure}

\subsection{Effect of Adaptive Search Decomposition}

To answer RQ2, we compare ACES with four controlled variants that modify how its search partition is constructed and updated. ACES-ft retains fixed full-team search. ACES-rd uses random partitions with the same group-size profile and update schedule as ACES. ACES-st freezes the first coupling-guided partition obtained after critic warm-up for the remainder of training. ACES-pa evolves each agent policy as a separate subproblem. All variants use their respective partitions for evolutionary updates and scheduled policy injection, with all other training components unchanged.

As shown in Fig.~\ref{fig:partition-variants}, ACES achieves the highest final mean performance on both the continuous-control Ant-v5 $4\times2$ task and the discrete-control MMM2 map. Its advantage over ACES-ft shows the benefit of decomposing fixed full-team search, while the gain over ACES-rd shows that matching group sizes alone is insufficient without coupling-guided policy assignment. The gap over ACES-st highlights the benefit of adapting the partition throughout training. ACES-pa performs worst, indicating that fully separating agent policies eliminates the joint policy changes needed for coordination. These results show that effective search decomposition should be coupling-guided and adaptive while retaining necessary joint policy variation.
Across the evaluated tasks, the learned partitions reduce the task-wise average fraction of policies jointly varied per evolutionary update to 28-41\%, from 100\% under ACES-ft, directly demonstrating a substantial reduction in effective joint-search dimensionality.

Figure~\ref{fig:partition-gains} compares ACES with ACES-ft across six tasks, demonstrating that adaptive decomposition enables ACES to produce higher-performing policies through evolutionary search while consistently improving MARL performance.

Together, these results show that coupling-guided adaptive decomposition provides a more effective organization for MARL–EA collaboration, improving the performance of both EA and MARL policies.

\subsection{Search Coupling and Learned Decompositions}

\begin{figure}[t]
    \centering
    \makebox[0.43\columnwidth][c]{%
        \includegraphics[height=0.314\columnwidth]{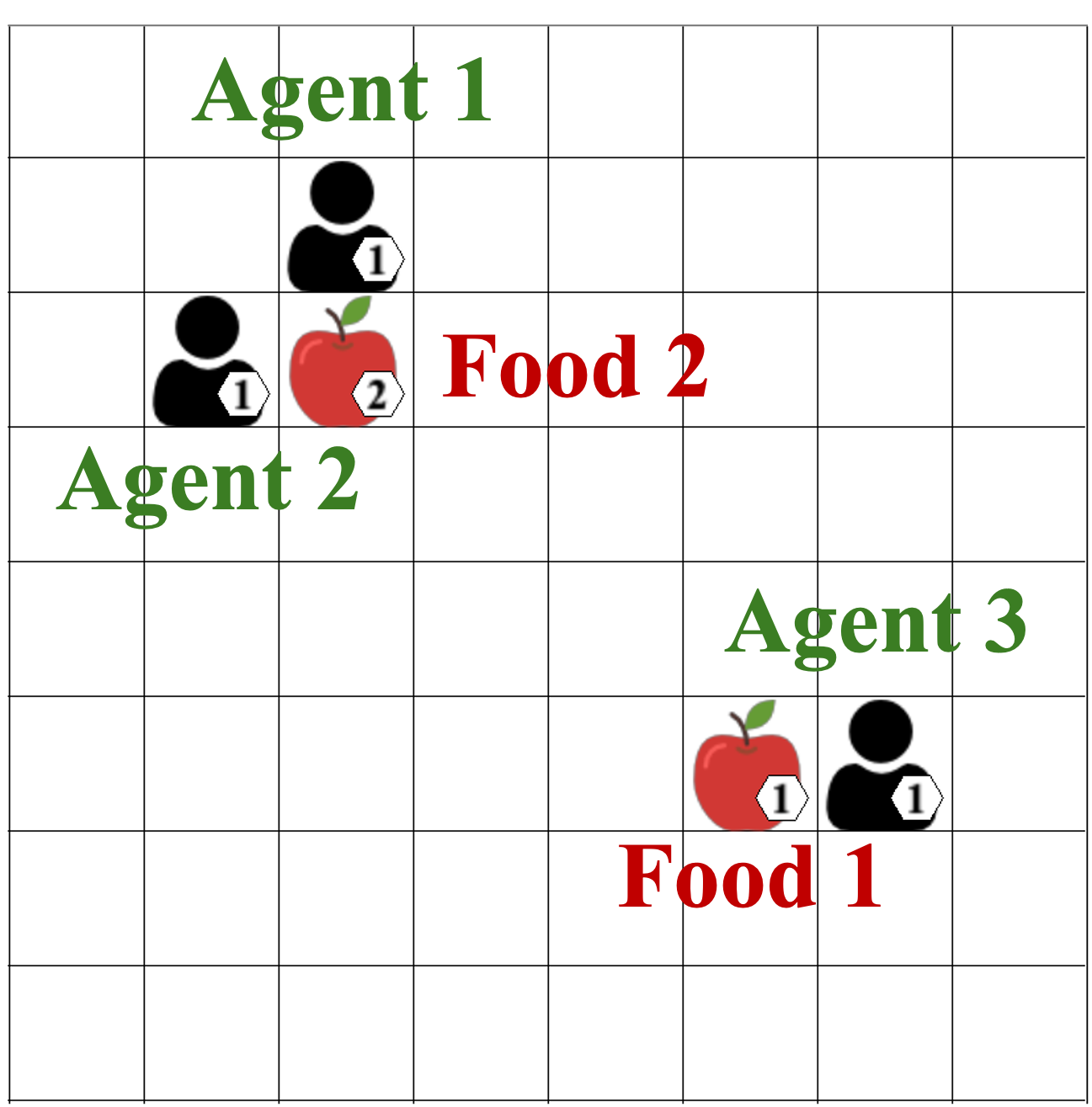}}%
    \hfill
    \makebox[0.54\columnwidth][c]{%
        \includegraphics[height=0.340\columnwidth]{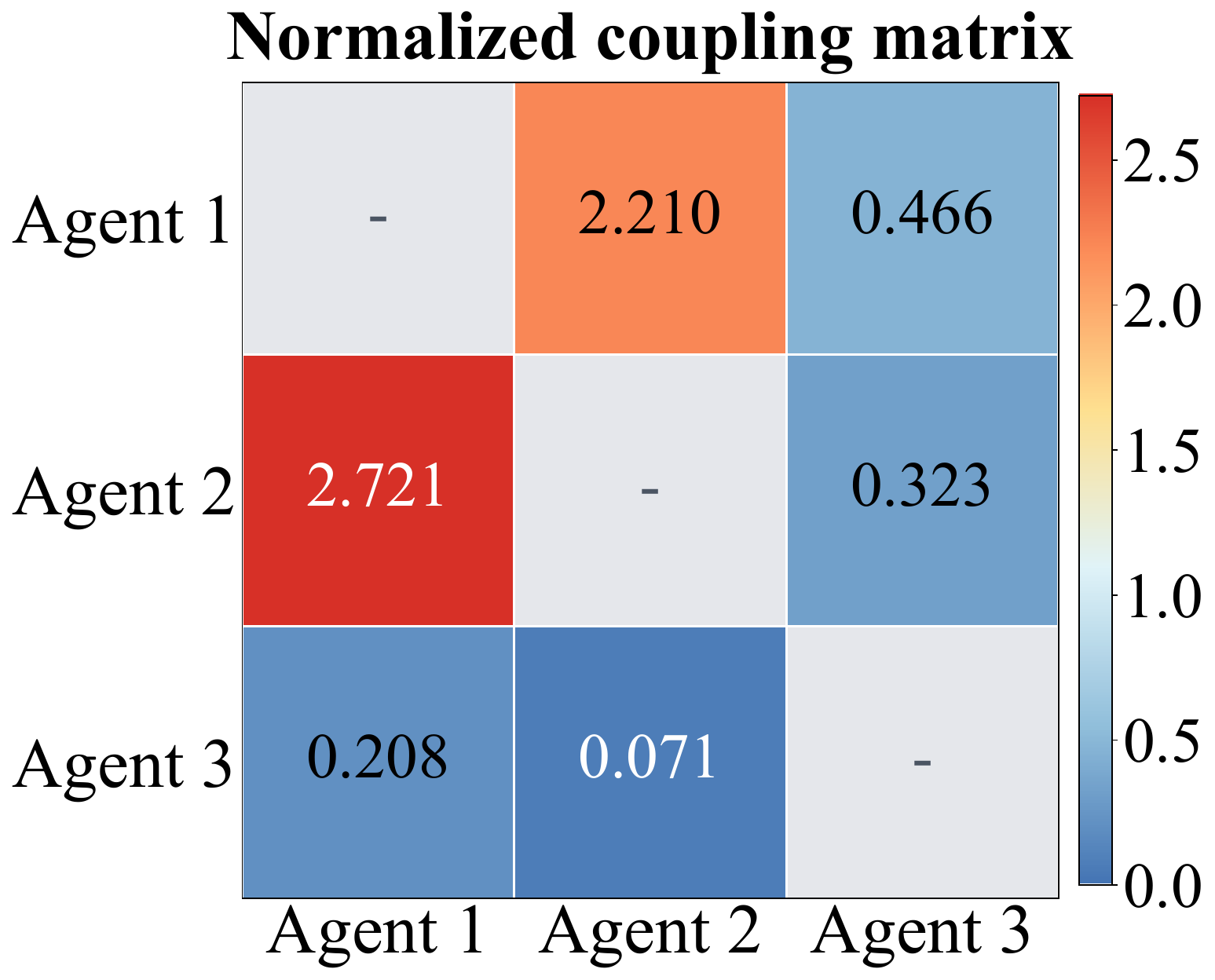}}\\[-1mm]
    \makebox[0.43\columnwidth][c]{{\small (a) Controlled LBF task}}%
    \hfill
    \makebox[0.54\columnwidth][c]{{\small (b) Estimated coupling matrix}}
    \caption{Controlled LBF task and critic-derived coupling. (a) Agents 1 and 2 jointly collect the level-2 food, while Agent 3 independently collects the level-1 food. (b) Five-seed mean normalized coupling at 75\% (lower triangle) and 25\% (upper triangle) of training; both checkpoints yield $\{\{1,2\},\{3\}\}$.}
    \label{fig:lbf-coupling}
\end{figure}

To answer RQ3, we first examine whether critic-derived coupling aligns with an interpretable coordination pattern in the controlled LBF instance. Agents 1 and 2 must cooperate to collect the level-2 food, whereas Agent 3 independently collects the level-1 food (Fig.~\ref{fig:lbf-coupling}(a)). At both 25\% and 75\% of training, their coupling is substantially larger than the cross-pair couplings, and all five seeds yield the partition $\{\{1,2\},\{3\}\}$ (Fig.~\ref{fig:lbf-coupling}(b)). Thus, critic-derived coupling aligns with the designed coordination structure.

\begin{figure}[t]
    \centering
    % Align the visible centers of the two panels.
    \raisebox{8pt}{\includegraphics[width=0.30\columnwidth]{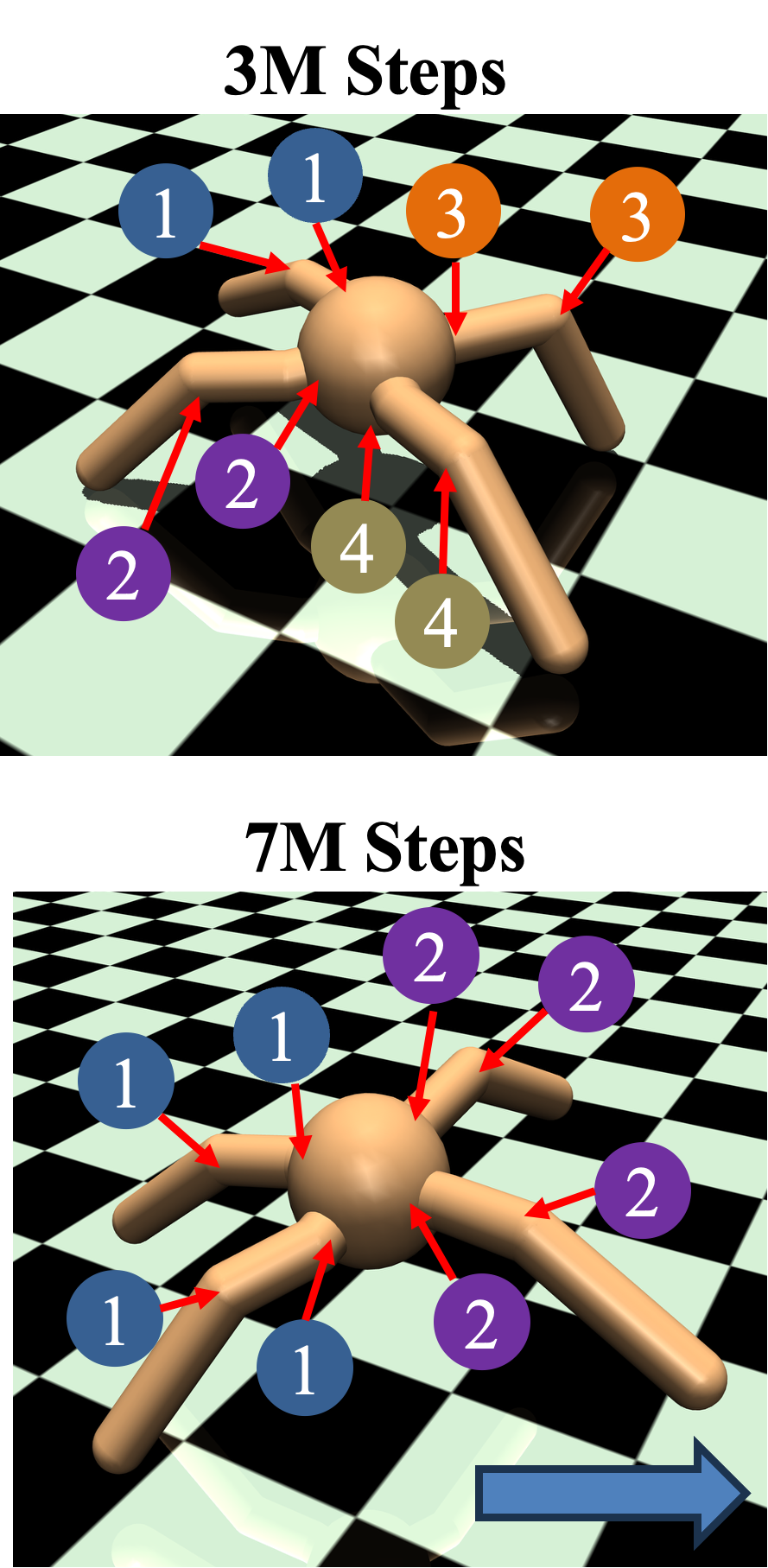}}\hfill
    \includegraphics[width=0.68\columnwidth]{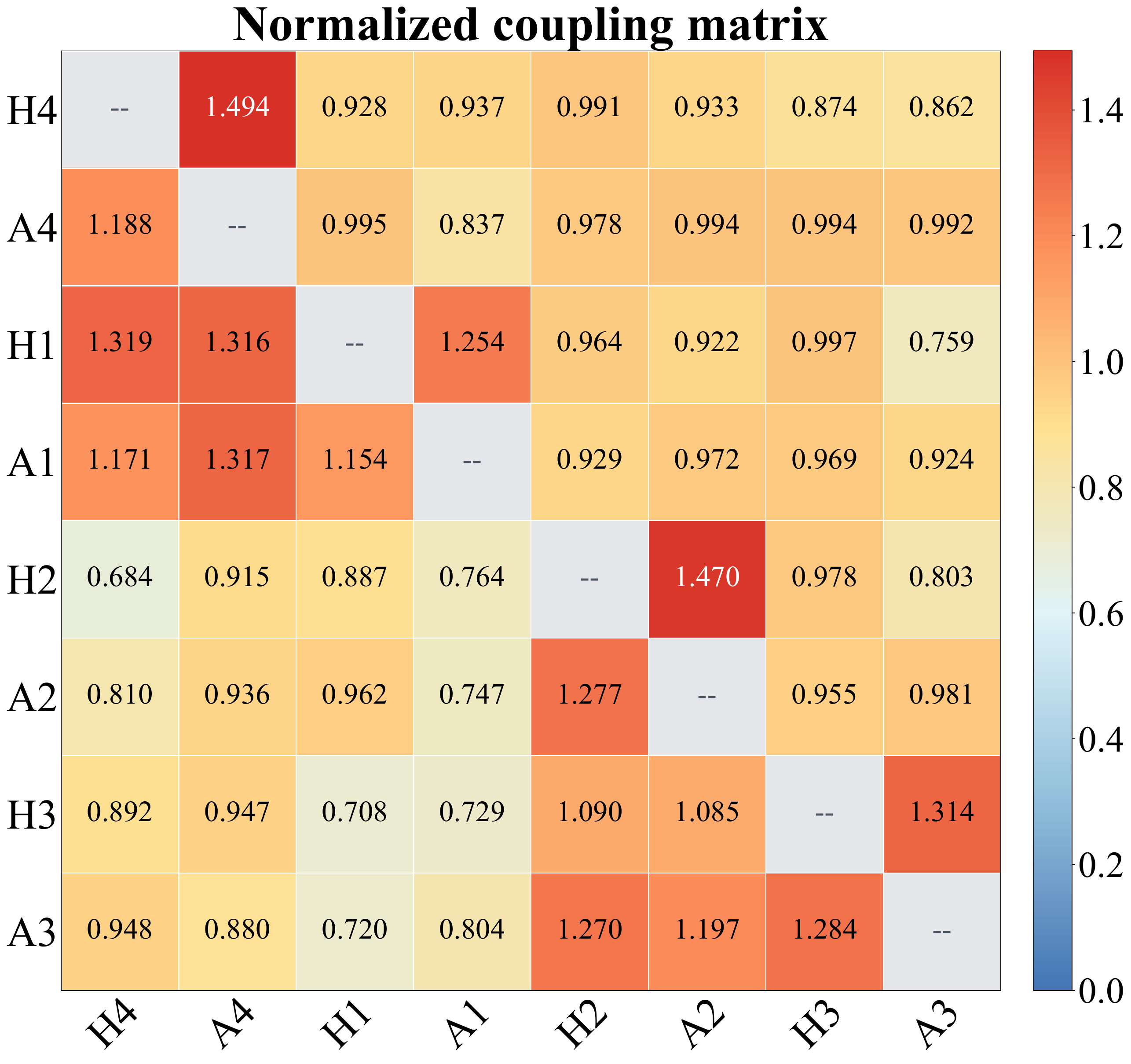}
    \caption{Evolution of ACES's search decomposition on Ant-v5 $8\times1$. Left: partitions at 3M (top) and 7M (bottom) steps; colors denote subproblems, and the arrow indicates the forward direction. Right: normalized critic-derived coupling at 3M (upper triangle) and 7M (lower triangle); H/A denote hip/ankle policies.}
    \label{fig:ant-partition-evolution}
\end{figure}

We next examine how ACES's search decomposition evolves on Ant-v5 $8\times1$, where each agent policy controls one hip or ankle actuator. Figure~\ref{fig:ant-partition-evolution} shows a representative trajectory: at 3M steps, ACES forms four leg-level subproblems, each pairing the hip and ankle policies of one leg; at 7M steps, the coupling structure changes and the partition reorganizes into front- and rear-leg subproblems. Stage-dependent regrouping is also observed in the other runs, although the resulting partitions and transition timing vary. Together with the controlled LBF result, this shows that critic-derived coupling captures interpretable policy dependencies and yields stage-dependent search decompositions.

%% file: sections/05_conclusion.tex
\section{Conclusion}

ACES addresses the structural mismatch between fixed full-team evolutionary search and nonuniform, evolving policy dependencies by using critic-derived coupling to adaptively decompose search and coevolve coupling-aligned policy groups. Across MAMuJoCo and SMAC, ACES consistently improves its MARL backbones, achieves broad gains over strong MARL and hybrid MARL--EA baselines, and produces higher-performing complete-team policies through evolutionary search. Further analyses show that coupling-guided adaptive decomposition reduces joint-search scope and outperforms alternative search organizations, while the resulting partitions are interpretable and evolve during training. Overall, ACES extends MARL--EA integration to adaptive evolutionary search organization. We evaluate only fully cooperative tasks with fixed teams. Future work will explore dynamic teams and large-scale multi-agent optimization.

%% file: appendix/appendix.tex
% Input this file after the bibliography in the extended manuscript.
% The main document needs amsmath, array, booktabs, caption, graphicx, and url.
\twocolumn[{\section*{\LARGE Appendices}}]

\appendix
\setcounter{secnumdepth}{2}
\setcounter{dbltopnumber}{4}

% Retain the original appendix numbering for figures, tables, and equations.
\counterwithin*{figure}{section}
\counterwithin*{table}{section}
\counterwithin*{equation}{section}
\renewcommand{\thefigure}{\thesection\arabic{figure}}
\renewcommand{\thetable}{\thesection\arabic{table}}
\renewcommand{\theequation}{\thesection\arabic{equation}}

\input{appendix/sections/A_implementation}
\input{appendix/sections/B_metrics}
\input{appendix/sections/C_extended_ablations}
\FloatBarrier % Place Appendix C tables before Appendix D begins.
\input{appendix/sections/D_additional_decompositions}
\input{appendix/sections/E_complexity}

%% file: appendix/sections/A_implementation.tex
\section{Implementation Details and Hyperparameters}
\label{app:implementation}

Experiments were conducted on two hardware platforms: a system with two
2.6\,GHz AMD EPYC processors, 512\,GB of RAM, and two NVIDIA GeForce RTX 3080
GPUs; and an Apple MacBook Pro (M4) with 24\,GB of unified memory.

\subsection{Base Implementations and Training Protocol}

\paragraph{Implementation sources.}
Table~\ref{tab:reference_codebases} summarizes the reference implementations
for all MARL backbones and baselines. For MAMuJoCo, the
MATD3~\citep{ackermann2019reducing} backbone and EA~\citep{khadka2018evolution}
baseline are based on the RACE codebase, whereas FACMAC~\citep{peng2021facmac}
follows the authors' released implementation for SMAC. We use the released
implementations of RACE~\citep{li2023race}, HASAC~\citep{liu2024maximum}, and
QMIX~\citep{rashid2020monotonic}. Our benchmark-specific implementation of
MERL~\citep{majumdar2020evolutionary} follows the training procedure and
hyperparameters of the authors' release.

\begin{center}
\begin{minipage}{\columnwidth}
    \centering
    \footnotesize
    \setlength{\tabcolsep}{3pt}
    \begin{tabular}{@{}>{\raggedright\arraybackslash}p{0.34\columnwidth}
                        >{\raggedright\arraybackslash}p{0.60\columnwidth}@{}}
        \toprule
        Algorithm(s) & Reference codebase \\
        \midrule
        MATD3, EA, and RACE
        & \url{https://github.com/yeshenpy/RACE} \\
        FACMAC 
        & \url{https://github.com/oxwhirl/facmac} \\
        HASAC 
        & \url{https://github.com/PKU-MARL/HARL} \\
        QMIX
        & \url{https://github.com/oxwhirl/pymarl} \\
        MERL
        & \url{https://github.com/ShawK91/MERL} \\
        \bottomrule
    \end{tabular}
    \captionof{table}{Reference codebases for the MARL backbones and
    baselines. MERL denotes the source of the training procedure and
    hyperparameters used in our benchmark-specific implementation.}
    \label{tab:reference_codebases}
\end{minipage}
\end{center}

\paragraph{Training protocol.}
All methods use the same task versions and environment-interaction budget for
each task. All MAMuJoCo tasks use 10M environment steps, while all SMAC maps
use 2M environment steps. For hybrid MARL--EA methods, interactions from both
MARL data collection and evolutionary evaluation count toward this budget.
Except for the adaptations needed to align task interfaces, interaction
budgets, and evaluation protocols, we retain the algorithm-specific update
rules and recommended configurations of each baseline.
Appendix~\ref{app:metrics} specifies the performance metrics and
statistical aggregation protocols.

\paragraph{Normalization.}
On MAMuJoCo, ACES and its partition variants freeze the running normalization
statistics after the first 10\% of training. The MATD3 baseline continues
updating these statistics throughout training. Appendix~\ref{app:normalization_ablation}
compares the two methods under matched normalization schedules.

\paragraph{Network architectures.}
For MAMuJoCo, each decentralized MATD3 actor and each centralized critic uses
a two-hidden-layer MLP with 256 units per layer and ReLU activations. Actor
outputs use a Tanh activation, and the corresponding target networks mirror
the online architectures. For SMAC, each decentralized FACMAC actor uses an
FC--GRU architecture with a 64-dimensional hidden state and a linear action
head. The centralized FACMAC critic uses two-layer 64-unit agent-specific
utility networks and a QMIX mixer with a 32-unit mixing layer and two-layer
64-unit hypernetworks. Unless otherwise stated, the remaining backbone
settings follow the corresponding released implementations.

\subsection{ACES Implementation}

ACES is built on the hybrid MARL--EA implementation released with
RACE~\citep{li2023race}. We retain its evolutionary operators,
experience-sharing mechanism, and policy-injection protocol, while replacing
fixed full-team evolution with coupling-guided group-level search.
Specifically, the inherited evolutionary operators are applied only to the
current policy group, whose candidates are assembled with the context
complement and evaluated as complete-team policies. The same partition also
determines the scope of MARL-to-EA policy injection.

ACES initializes the context policy with the MARL team policy and the EA
population with mutated copies of the MARL team policy. During critic
warm-up, $\mathcal{P}=\{\mathcal{N}\}$, so evolution operates on the full
team. Coupling estimation uses 128 samples from recent MARL trajectories and
another 128 from trajectories generated by evolutionary elites, giving a
total batch size of $B=256$.

After warm-up, ACES periodically updates the partition without reinitializing
the population. Groups are optimized in a randomly shuffled round-robin order.
Within each group evaluation, all candidates share the same context complement,
and the best candidate updates the corresponding context components before
evolutionary variation. At each scheduled injection, the MARL actor components
of the current group replace the corresponding components in the lowest-fitness
non-elite population member. The updated context is used for subsequent group
evaluation and coupling estimation.

\subsection{ACES Hyperparameters}

Table~\ref{tab:aces_hyperparameters} lists the key implementation
hyperparameters used by ACES; all other settings follow the base
implementations.

\begin{center}
\begin{minipage}{\columnwidth}
    \centering
    \small
    \setlength{\tabcolsep}{2pt}
    \begin{tabular}{@{}lcc@{}}
        \toprule
        Hyperparameter & MAMuJoCo & SMAC \\
        \midrule
        Population size $M$ & 5 & 5 \\
        Group-evaluation rollouts $R_{\mathrm{eval}}$
        & 1 & 1 \\
        Number of target critics $L$ & 2 & 1 \\
        Coupling batch $B$ (MARL/EA) & 256 (128/128) & 256 (128/128) \\
        Critic warm-up & 1.0M steps & 0.2M steps \\
        Decomposition interval & 1.5M steps & 0.3M steps \\
        Granularity coefficient $\lambda$ & 1.0 & 1.0 \\
        Mean-coupling tolerance $\epsilon$ & $10^{-8}$ & $10^{-8}$ \\
        \bottomrule
    \end{tabular}
    \captionof{table}{Key hyperparameters of ACES. The group-evaluation rollout count
    $R_{\mathrm{eval}}$ is set to match the corresponding full-team
    evolutionary baseline. The critic warm-up and decomposition interval
    correspond to 10\% and 15\% of the task-specific training budget,
    respectively.}
    \label{tab:aces_hyperparameters}
\end{minipage}
\end{center}

%% file: appendix/sections/B_metrics.tex
\section{Evaluation Metrics and Statistical Protocols}
\label{app:metrics}

\subsection{Performance Metrics and Final Results}
\label{app:final_performance}

\begin{table*}[t]
    \centering
    \small
    \setlength{\tabcolsep}{3pt}
    \begin{tabular}{@{}lcccccc@{}}
        \toprule
        Task & MATD3 & HASAC & EA & MERL & RACE & \textbf{ACES} \\
        \midrule
        Walker2d-v5 $2\times3$         & $4784 \pm 204$ & $6571 \pm 247$ & $3188 \pm 441$ & $5375 \pm 484$ & $5617 \pm 160$ & $\mathbf{6689 \pm 268}$ \\
        Hopper-v5 $3\times1$           & $3392 \pm 205$ & $\mathbf{3689 \pm 235}$ & $1817 \pm 213$ & $2736 \pm 273$ & $3476 \pm 204$ & $3440 \pm 146$ \\
        Ant-v5 $4\times2$              & $5339 \pm 249$ & $6386 \pm 65$ & $2923 \pm 560$ & $5557 \pm 193$ & $6041 \pm 134$ & $\mathbf{6978 \pm 141}$ \\
        Walker2d-v5 $6\times1$         & $5544 \pm 290$ & $5878 \pm 291$ & $2246 \pm 594$ & $4166 \pm 537$ & $6529 \pm 178$ & $\mathbf{6859 \pm 289}$ \\
        HalfCheetah-v5 $6\times1$      & $10698 \pm 494$ & $12002 \pm 345$ & $2174 \pm 259$ & $9068 \pm 670$ & $11652 \pm 637$ & $\mathbf{12923 \pm 267}$ \\
        Ant-v5 $8\times1$              & $5165 \pm 205$ & $5942 \pm 251$ & $1920 \pm 196$ & $3640 \pm 416$ & $5303 \pm 184$ & $\mathbf{6661 \pm 271}$ \\
        ManySegmentSwimmer $10\times2$ & $270 \pm 19$ & $363 \pm 11$ & $94 \pm 41$ & $263 \pm 33$ & $293 \pm 16$ & $\mathbf{393 \pm 14}$ \\
        HumanoidStandup $17\times1$    & $143038 \pm 5989$ & $150628 \pm 3733$ & $81987 \pm 10385$ & $135536 \pm 4322$ & $139589 \pm 5210$ & $\mathbf{158523 \pm 2553}$ \\
        \bottomrule
    \end{tabular}
    \caption{Final evaluation episode returns on MAMuJoCo. Each entry reports
    the mean $\pm$ the half-width of the 95\% Student-$t$ confidence interval
    over five seeds.}
    \label{tab:mamujoco_full_results}
\end{table*}

For MAMuJoCo, performance is measured by the undiscounted episode return of
the complete multi-agent team. For SMAC, performance is measured by the test
win rate. Evaluation policies act without exploration noise.
For the main benchmark results and the partition comparison in
Appendix~\ref{app:partition_comparison}, each task--method pair uses five
independent runs with random seeds $\{1,2,3,4,5\}$.

In these comparisons, we compute final performance for each seed $s$ by
averaging the last ten evaluation checkpoints:
\begin{equation}
    \bar{J}_s
    =
    \frac{1}{10}
    \sum_{q=1}^{10} J_{s,q},
    \label{eq:final_performance}
\end{equation}
where $J_{s,q}$ is the performance at the $q$-th checkpoint in this final
window. We first compute $\bar{J}_s$ independently for each of the five seeds
and then report their mean and 95\% Student-$t$ confidence interval. Thus,
independent runs, rather than checkpoints from the same run, form the units
of statistical analysis. Table~\ref{tab:mamujoco_full_results} reports the
final evaluation returns for all eight MAMuJoCo tasks.

\subsection{Relative Performance Gains}

We compute the final-window performance gain of ACES relative to ACES-ft.
For the evolutionary comparison, ACES is represented by its context
complete-team policy, whereas ACES-ft is represented by its population elite.
For the MARL comparison, we evaluate the MARL team policies learned by the two
methods.

For method $x$ and seed $s$, let
\begin{equation}
    \bar{J}_{s}^{x}
    =
    \frac{1}{Q_s}
    \sum_{q=1}^{Q_s} J_{s,q}^{x},
    \label{eq:gain_window}
\end{equation}
where the $Q_s$ checkpoints are matched by environment step and lie in the
final 10\% of training. The seed-level relative gain is
\begin{equation}
    G_s
    =
    100
    \frac{
        \bar{J}_{s}^{\mathrm{ACES}}
        -
        \bar{J}_{s}^{\mathrm{ACES\text{-}ft}}
    }{
        \left|\bar{J}_{s}^{\mathrm{ACES\text{-}ft}}\right|
    }.
    \label{eq:relative_gain}
\end{equation}
The absolute denominator keeps the direction of improvement consistent when
episode returns are negative. ACES and ACES-ft are paired by random seed and
checkpoint, and their policies use the same action-selection rule and number
of evaluation episodes. We compute $G_s$ for each paired seed and report its
mean and 95\% Student-$t$ confidence interval over five seeds.

\subsection{Active Search-Group Size}
\label{app:active_group_size}

We measure the scope of joint evolutionary variation using the normalized
active-group size. Let $\mathcal{G}_t$ denote the policy group selected at the
$t$-th evolutionary update and let $T$ be the total number of evolutionary
updates over training. The average active-group fraction is
\begin{equation}
    A
    =
    \frac{1}{T}
    \sum_{t=1}^{T}
    \frac{|\mathcal{G}_t|}{N},
    \label{eq:active_group_size}
\end{equation}
where $N$ is the number of agent policies. During critic warm-up,
$\mathcal{G}_t=\mathcal{N}$ and hence $|\mathcal{G}_t|=N$, because ACES uses
full-team search. Thus, $NA$ is the average number of policies jointly varied
per evolutionary update and $100A$ is its percentage of the full team. We
compute $A$ independently for each seed and report the five-seed mean. Fixed
full-team search has $A=1$.

\begin{table}[t]
    \centering
    \footnotesize
    \setlength{\tabcolsep}{3pt}
    \begin{tabular}{@{}lcc@{}}
        \toprule
        Task & \shortstack{Active group\\size}
        & \shortstack{Fraction of\\team (\%)} \\
        \midrule
        Ant-v5 $4\times2$              & 1.53 & 38.2 \\
        Ant-v5 $8\times1$              & 3.17 & 39.7 \\
        Walker2d-v5 $6\times1$         & 2.47 & 41.2 \\
        ManySegmentSwimmer $10\times2$ & 3.06 & 30.6 \\
        3s5z                            & 2.67 & 33.3 \\
        MMM2                            & 2.80 & 28.0 \\
        \bottomrule
    \end{tabular}
    \caption{Average active-group sizes over the complete training process,
    including critic warm-up. Values are five-seed means; the fraction
    normalizes the active group size by the team size.}
    \label{tab:active_group_size}
\end{table}

Across these six tasks, ACES jointly varies 28.0--41.2\% of the team policies per
evolutionary update on average over the complete training process, compared
with 100\% under ACES-ft. This reduction quantifies the smaller effective scope
of each joint evolutionary subproblem.

%% file: appendix/sections/C_extended_ablations.tex
\section{Extended Ablation Results}
\label{app:extended_ablations}

\subsection{Extended Variant Comparison}
\label{app:partition_comparison}

\begin{table*}[t]
    \centering
    \small
    \setlength{\tabcolsep}{6pt}
    \begin{tabular}{@{}lccccc@{}}
        \toprule
        Task & ACES-ft & ACES-rd & ACES-st & ACES-pa & ACES \\
        \midrule
        Ant-v5 $4\times2$              & $6145 \pm 340$ & $5676 \pm 85$ & $6711 \pm 121$ & $4716 \pm 478$ & $\mathbf{6978 \pm 141}$ \\
        Ant-v5 $8\times1$              & $4638 \pm 240$ & $5082 \pm 356$ & $5645 \pm 292$ & $4058 \pm 417$ & $\mathbf{6661 \pm 271}$ \\
        Walker2d-v5 $6\times1$         & $5289 \pm 453$ & $5461 \pm 353$ & $6243 \pm 290$ & $4096 \pm 459$ & $\mathbf{6859 \pm 289}$ \\
        ManySegmentSwimmer $10\times2$ & $312 \pm 29$ & $282 \pm 23$ & $335 \pm 16$ & $215 \pm 45$ & $\mathbf{393 \pm 14}$ \\
        \bottomrule
    \end{tabular}
    \caption{Extended ablation results on MAMuJoCo. Each entry reports the
    final episode return as the mean $\pm$ the half-width of the 95\%
    Student-$t$ confidence interval over five seeds. The highest mean in each
    row is bolded.}
    \label{tab:extended_ablation_mamujoco}
\end{table*}

\begin{table*}[t]
    \centering
    \small
    \setlength{\tabcolsep}{6pt}
    \begin{tabular}{@{}lccccc@{}}
        \toprule
        Map & ACES-ft & ACES-rd & ACES-st & ACES-pa & ACES \\
        \midrule
        3s5z & $92.6 \pm 2.5$ & $89.1 \pm 3.6$ & $94.2 \pm 2.6$ & $86.1 \pm 4.5$ & $\mathbf{98.9 \pm 0.5}$ \\
        MMM2 & $73.2 \pm 5.5$ & $67.3 \pm 9.5$ & $82.8 \pm 6.1$ & $59.7 \pm 8.2$ & $\mathbf{94.1 \pm 5.3}$ \\
        \bottomrule
    \end{tabular}
    \caption{Extended ablation results on SMAC. Each entry reports the final
    test win rate (\%) as the mean $\pm$ the half-width of the 95\%
    Student-$t$ confidence interval over five seeds. The highest mean in each
    row is bolded.}
    \label{tab:extended_ablation_smac}
\end{table*}

We compare search organizations across six tasks from MAMuJoCo and SMAC.
ACES-ft retains fixed full-team search; ACES-rd uses random size-matched partitions;
ACES-st fixes the first coupling-guided partition obtained after critic
warm-up; and ACES-pa evolves each policy separately. Each variant uses its
respective partition for evolutionary updates and scheduled policy injection.
The variants therefore differ only in the partition-construction rule and
whether the partition is updated during training; all other training components
remain unchanged. Final performance follows the protocol defined in
Appendix~\ref{app:final_performance}.

Across all six tasks in Tables~\ref{tab:extended_ablation_mamujoco}
and~\ref{tab:extended_ablation_smac}, ACES achieves the highest final mean
performance among the controlled variants. These results extend the main-text
finding that effective search decomposition should be coupling-guided and
adaptive while preserving necessary joint policy variation.

\subsection{Sensitivity to Decomposition Hyperparameters}

We examine sensitivity to the granularity coefficient $\lambda$ and the
decomposition update interval $I_{\mathrm{dec}}$, which control partition
granularity and how frequently the search organization is refreshed,
respectively. We evaluate $\lambda\in\{0.5,1.0,2.0\}$ and
$I_{\mathrm{dec}}\in\{5\%,15\%,25\%\}$, varying one parameter at a time while
fixing the other at its default. Here, $I_{\mathrm{dec}}$ is expressed as a
percentage of the task-specific training budget. All configurations use the
same training budget and evaluation protocol.

\begin{figure*}[t]
    \centering
    \includegraphics[width=0.247\textwidth]{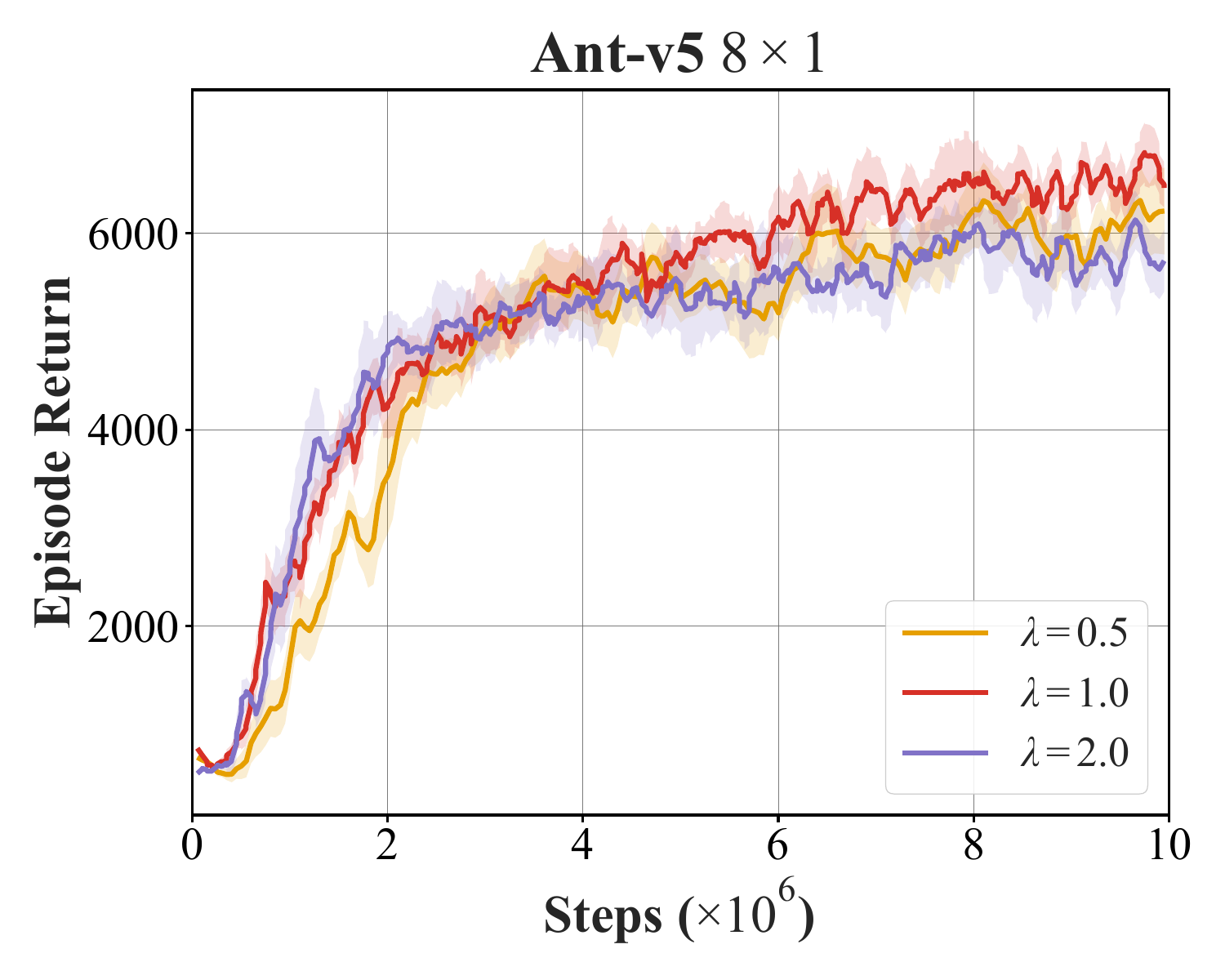}%
    \hfill
    \includegraphics[width=0.247\textwidth]{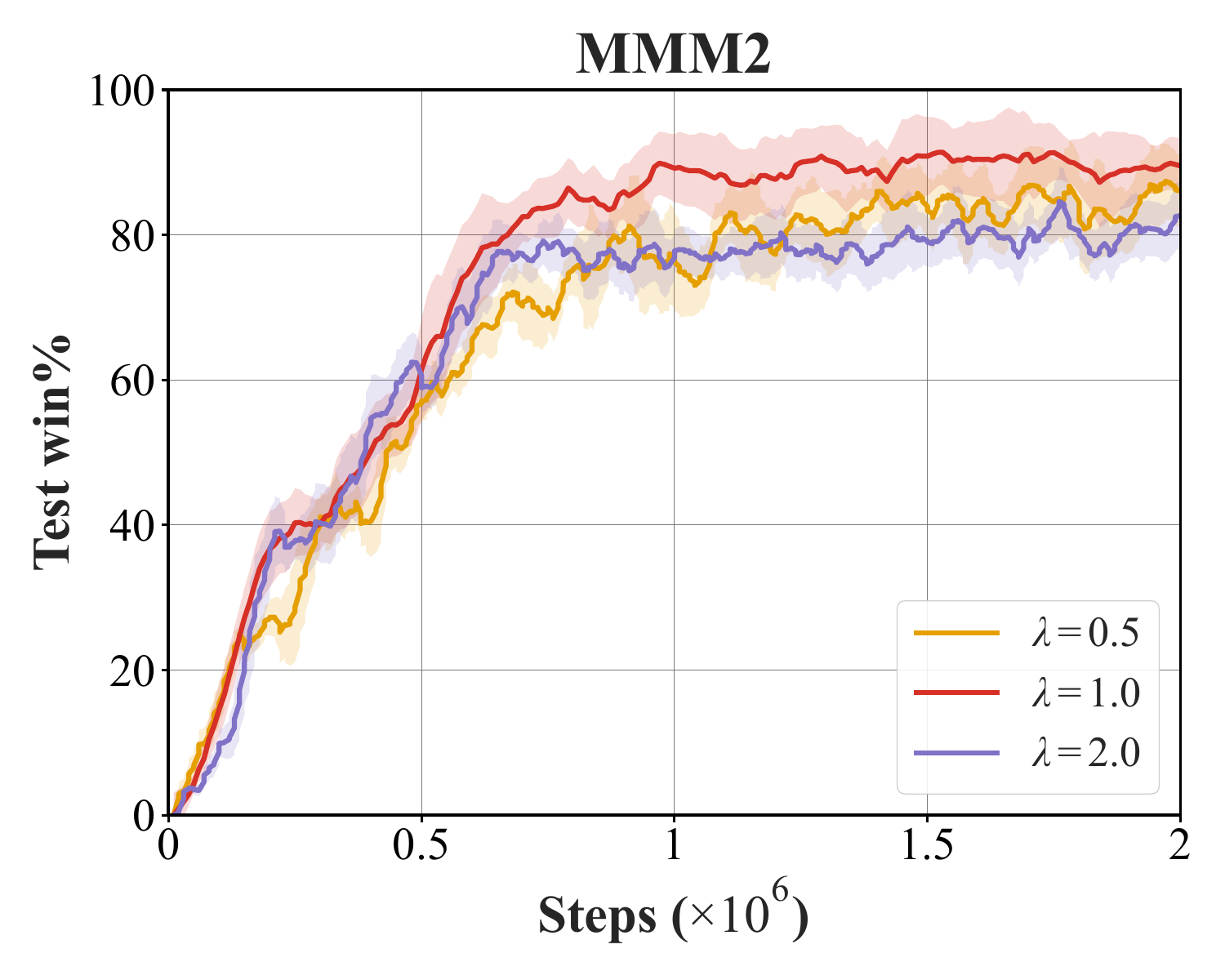}%
    \hfill
    \includegraphics[width=0.247\textwidth]{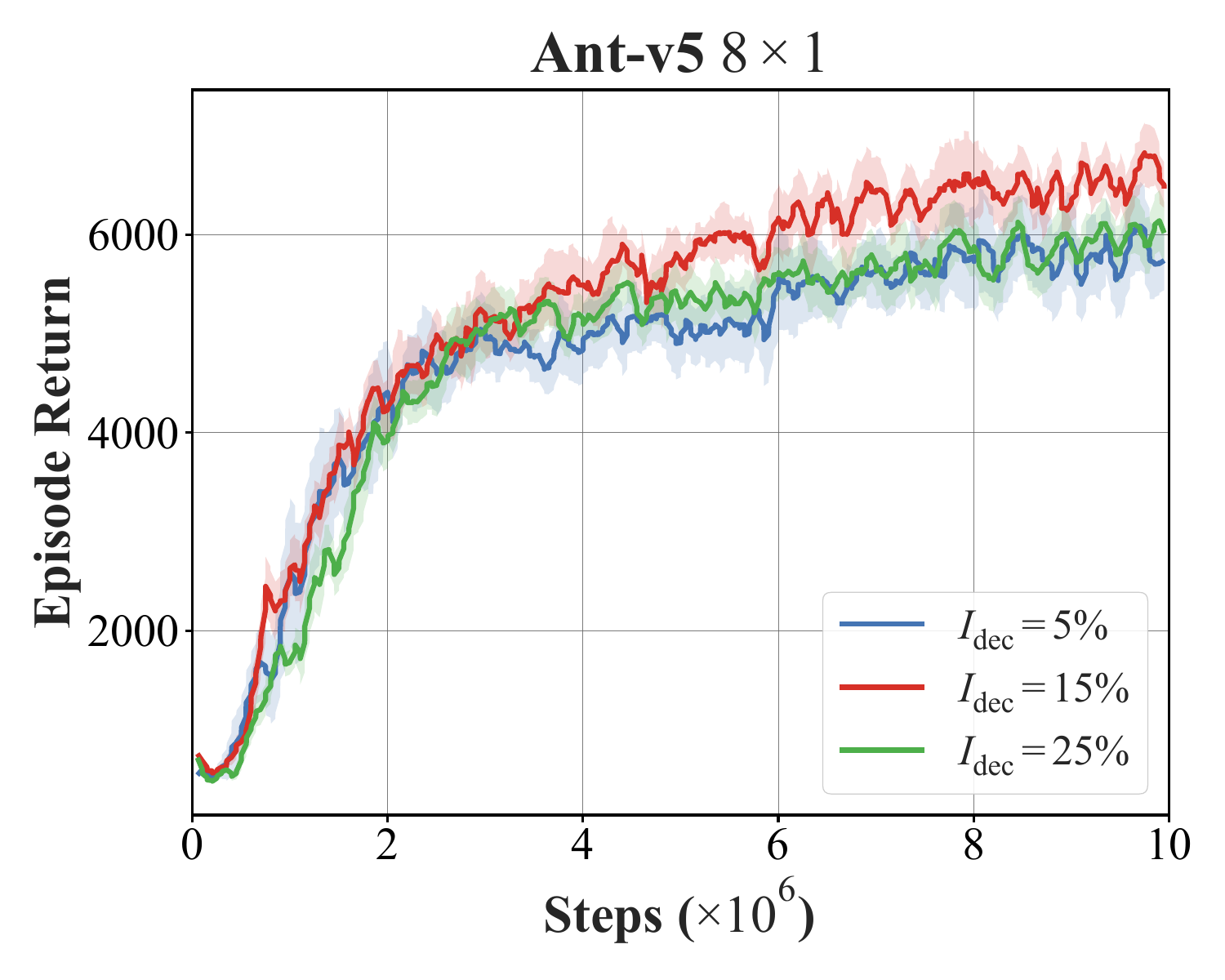}%
    \hfill
    \includegraphics[width=0.247\textwidth]{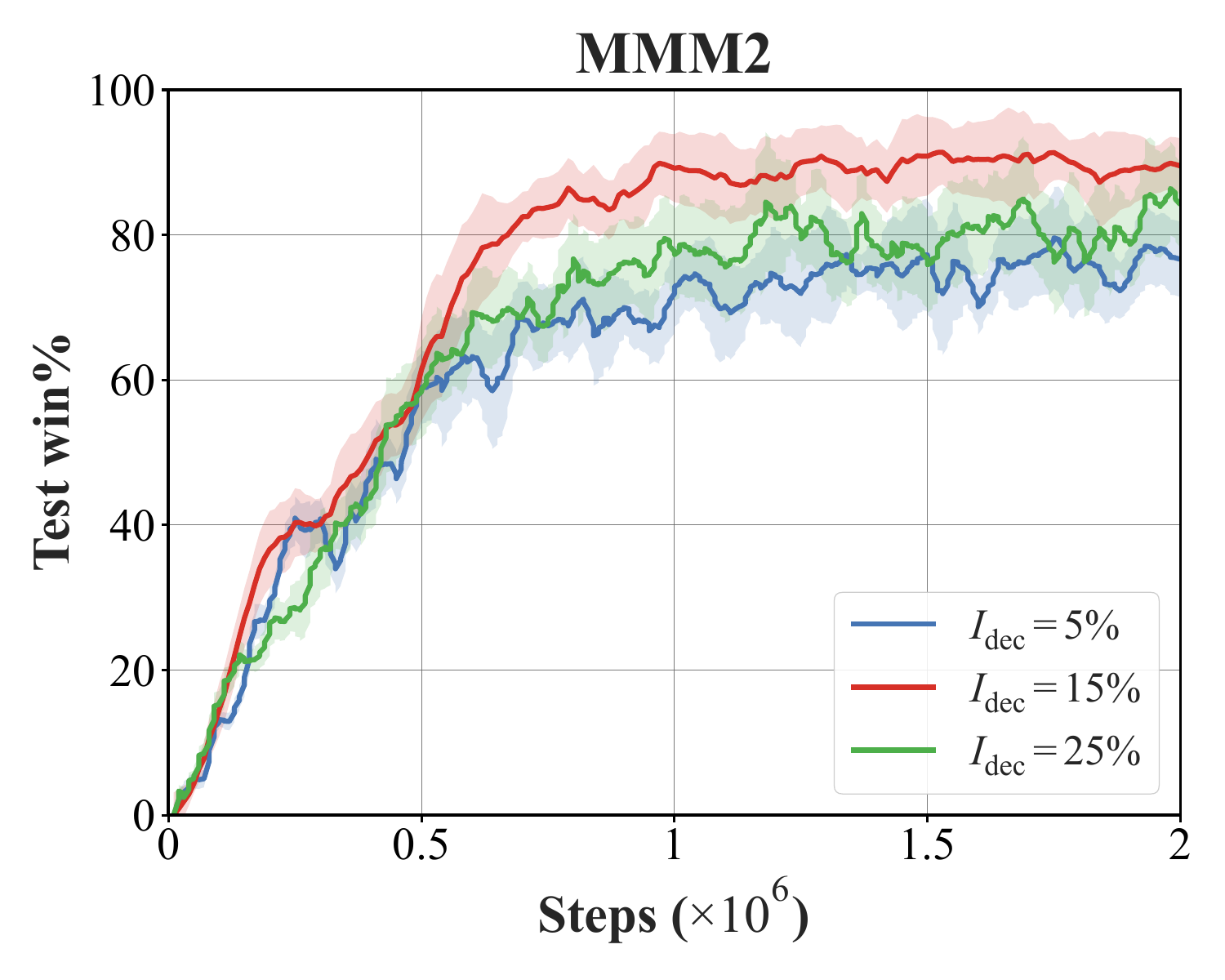}
    \caption{Hyperparameter sensitivity on Ant-v5 $8\times1$ and MMM2. From
    left to right, the first two panels vary $\lambda$ on Ant-v5 and MMM2,
    and the last two vary $I_{\mathrm{dec}}$ in the same task order. Each
    study varies one hyperparameter while holding the other at its default
    ($\lambda=1.0$ and $I_{\mathrm{dec}}=15\%$). Curves and shaded regions
    show means and 95\% confidence intervals over five seeds.}
    \label{fig:decomposition_sensitivity}
\end{figure*}

In Fig.~\ref{fig:decomposition_sensitivity}, $\lambda=1.0$ achieves the
highest late-training mean on both tasks,
suggesting that the intermediate setting provides a useful balance between
reducing unnecessary joint search and preserving coordinated variation.
Similarly, $I_{\mathrm{dec}}=15\%$ yields the highest late-training mean among
the evaluated intervals, consistent with a useful balance between refreshing
the decomposition and retaining each partition long enough to guide search.
These results support the selected defaults on the representative continuous-
and discrete-control tasks.

\subsection{Normalization Ablation}
\label{app:normalization_ablation}

We compare ACES and MATD3 under matched normalization schedules on Ant-v5
$4\times2$ and $8\times1$.

\begin{table}[!htbp]
    \centering
    \small
    \setlength{\tabcolsep}{4pt}
    \begin{tabular}{@{}lcccc@{}}
        \toprule
        & \multicolumn{2}{c}{Ant-v5 $4\times2$}
        & \multicolumn{2}{c}{Ant-v5 $8\times1$} \\
        \cmidrule(lr){2-3}\cmidrule(lr){4-5}
        Schedule & MATD3 & ACES & MATD3 & ACES \\
        \midrule
        Update throughout & $5339$ & $\mathbf{6721}$ & $5165$ & $\mathbf{6538}$ \\
        Freeze after 10\% & $5047$ & $\mathbf{6978}$ & $4992$ & $\mathbf{6661}$ \\
        \bottomrule
    \end{tabular}
    \caption{Episode returns under matched normalization schedules. Each
    entry reports the mean over five seeds. The higher mean for each task
    and schedule is bolded.}
    \label{tab:normalization_ablation}
\end{table}

As shown in Table~\ref{tab:normalization_ablation}, ACES achieves higher mean
returns than MATD3 on both tasks under either schedule.

\subsection{Effects of Group-Level Evolution and Policy Injection}
\label{app:evolution_injection_ablation}

We vary the scope of evolution and MARL-to-EA policy injection on Ant-v5
$4\times2$ and MMM2. Grouped Evo applies group-level evolution with
full-team injection, and Grouped Inj applies full-team evolution with
group-level injection. ACES applies both operations at the group level,
while ACES-ft applies both to the full team.

\begin{table}[!htbp]
    \centering
    \small
    \setlength{\tabcolsep}{4pt}
    \begin{tabular}{@{}lcccc@{}}
        \toprule
        Variant & Evolution & Injection & Ant-v5 $4\times2$ & MMM2 \\
        \midrule
        ACES-ft     & Full team & Full team & $6145$ & $73.2$ \\
        Grouped Evo & Group     & Full team & $6732$ & $93.7$ \\
        Grouped Inj & Full team & Group     & $5927$ & $85.9$ \\
        ACES        & Group     & Group     & $\mathbf{6978}$ & $\mathbf{94.1}$ \\
        \bottomrule
    \end{tabular}
    \caption{Effects of group-level evolution and policy injection.
    Results are mean episode returns on Ant-v5 and mean test win rates (\%)
    on MMM2. The highest mean for each task is bolded.}
    \label{tab:evolution_injection_ablation}
\end{table}

In Table~\ref{tab:evolution_injection_ablation}, Grouped Evo achieves
higher means than ACES-ft on both tasks. Grouped Inj improves the mean win
rate on MMM2 but lowers the mean return on Ant-v5. Combining group-level
evolution and injection gives ACES the highest mean on both tasks.

%% file: appendix/sections/D_additional_decompositions.tex
\section{Additional Coupling-Guided Decomposition Trajectories}
\label{app:additional_decompositions}

\begin{table*}[t]
    \centering
    \small
    \setlength{\tabcolsep}{10pt}
    \begin{tabular}{@{}lccc@{}}
        \toprule
        Task
        & 25\% checkpoint
        & 50\% checkpoint
        & 75\% checkpoint \\
        \midrule
        Walker2d-v5 $6\times1$
        & $\{0,1,2,5\}\mid\{3,4\}$
        & $\{0,1,2\}\mid\{3,4,5\}$
        & $\{0,1\}\mid\{2,3,4,5\}$ \\
        HalfCheetah-v5 $6\times1$
        & $\{2\}\mid\{0,1\}\mid\{3,4,5\}$
        & $\{1,2\}\mid\{0,3\}\mid\{4,5\}$
        & $\{0,1,2\}\mid\{3,4,5\}$ \\
        \bottomrule
    \end{tabular}
    \caption{Selected coupling-guided search-partition trajectories on
    Walker2d-v5 $6\times1$ and HalfCheetah-v5 $6\times1$. For each task, we
    report the median-performing seed and the scheduled decomposition
    checkpoints closest to 25\%, 50\%, and 75\% of the task-specific training
    budget. Vertical bars separate policy groups.}
    \label{tab:additional_decomposition_trajectories}
\end{table*}
The main text visualizes representative critic-derived coupling matrices and
their induced partitions. To provide additional temporal and cross-task
evidence without repeating full coupling matrices, we report the
search-partition trajectories induced by the same coupling-estimation
procedure at additional decomposition checkpoints. Each partition is the
actual grouping used by ACES at the corresponding checkpoint. These sequences
summarize how the coupling-guided organization of evolutionary search changes
over training.

\paragraph{Cross-task decomposition trajectories.}
Table~\ref{tab:additional_decomposition_trajectories} reports selected
decomposition checkpoints for Walker2d-v5 $6\times1$ and HalfCheetah-v5
$6\times1$. In Walker2d-v5 $6\times1$, agents 0--5 control the right ankle, right
knee, right hip, left ankle, left knee, and left hip, respectively. In
HalfCheetah-v5 $6\times1$, they control the back hip, back knee, back ankle,
front hip, front knee, and front ankle, respectively. For each task, we select
the median-performing seed according to the final-performance protocol in
Appendix~\ref{app:final_performance}. The reported checkpoints are the
scheduled decomposition updates closest to 25\%, 50\%, and 75\% of the
task-specific training budget.

Appendix~\ref{app:active_group_size} quantifies the reduction in joint-search
scope. These trajectories show how the policy groups used for cooperative
coevolution evolve over training.

%% file: appendix/sections/E_complexity.tex
\section{Computational Complexity}
\label{app:complexity}

\paragraph{Coupling estimation and search decomposition.}
Let $N$ be the number of agents, $M$ the population size, $B$ the coupling
batch size, and $L$ the number of target critics. Let $C_{\pi}$ denote the
cost of evaluating all decentralized actors of one full-team policy on one
state--joint-observation sample, and let $C_Q$ denote the cost of constructing
and evaluating one centralized-critic query on one sample. ACES precomputes
the actions of the context policy and all $M$ population policies on the
coupling batch, costing $O(B(M+1)C_{\pi})$. The target-critic values of the
context action are shared across all policy pairs. For each of the
$\binom{N}{2}$ unordered policy pairs, ACES evaluates the two single
replacements and their paired replacement using all $L$ target critics. The
critic-query cost is therefore
\begin{equation*}
    O\!\left(
        BL\left[1+3\binom{N}{2}\right]C_Q
    \right).
\end{equation*}
The resulting coupling-estimation cost is
\begin{equation*}
    O(BMC_{\pi}+BLN^2C_Q).
\end{equation*}
The population size $M$ does not multiply the pairwise critic term because
population actions are precomputed and only one population individual is
selected for each $(b,i,j)$ tuple.

Constructing and storing the complete weighted coupling graph requires
$O(N^2)$ time and memory. Search decomposition is then performed on this
$O(N^2)$-edge graph using Leiden community detection. These operations occur
only at scheduled decomposition checkpoints and require no additional
environment rollouts. ACES therefore converts the value information already
learned by MARL into adaptive search guidance with periodic model-inference
and graph-partitioning overhead.

\paragraph{Full-team evolution versus group-level cooperative coevolution.}
Let $d_i$ be the number of parameters in agent $i$'s actor,
$D=\sum_{i=1}^{N}d_i$ the dimension of a full-team policy, and
$D_k=\sum_{i\in\mathcal{G}_k}d_i$ the dimension of the active group. Let
$C_{\mathrm{roll}}$ denote the cost of one complete-team rollout. Focusing on
complete-team candidate evaluation and parameter-level variation, and
omitting common selection costs and implementation-dependent policy-assembly
overhead, a full-team evolutionary update has dominant cost
\begin{equation*}
    O(MR_{\mathrm{eval}}C_{\mathrm{roll}}+MD),
\end{equation*}
where the two terms correspond to complete-team candidate evaluation and
parameter-level evolutionary variation, respectively. Under group-level
cooperative coevolution, the corresponding cost is
\begin{equation*}
    O(MR_{\mathrm{eval}}C_{\mathrm{roll}}+MD_k).
\end{equation*}
The rollout term is unchanged because every group candidate is assembled
with the context complement and evaluated as a complete-team policy. In
contrast, crossover and mutation operate only on the active group. When all
actor networks have equal size, the relative parameter scope of variation is
\begin{equation*}
    \frac{D_k}{D}
    =
    \frac{|\mathcal{G}_k|}{N}.
\end{equation*}

ACES optimizes one group per evolutionary update, so the per-update
complexity does not contain an additional factor equal to the number of
groups. A complete sweep over all groups consists of multiple such updates;
under a fixed environment-interaction budget, candidate evaluations are
distributed across groups over successive updates. Consequently, ACES does
not reduce the asymptotic complete-team rollout cost per update. Instead, it
reduces the parameter-level variation cost from $O(MD)$ to $O(MD_k)$ and
concentrates the available candidate evaluations on a lower-dimensional,
coupling-aligned subproblem.